\documentclass{article}

\input{glyphtounicode}
\usepackage{arxiv}

\usepackage[utf8]{inputenc}
\usepackage[T1]{fontenc}
\usepackage[colorlinks=true,linkcolor=blue!60!black,citecolor=blue!60!black,urlcolor=blue!60!black]{hyperref}
\usepackage{xurl}
\usepackage{array}
\usepackage{booktabs}
\usepackage{amsmath}
\usepackage{nicefrac}
\usepackage{microtype}
\usepackage{graphicx}
\usepackage{multirow}
\usepackage{xcolor}
\usepackage{textcomp}
\usepackage[title]{appendix}
\usepackage[numbers,sort&compress]{natbib}
\usepackage{doi}

\title{Wearable Data Beyond Screens: A Workshop Study Exploring Data Physicalization with Health-Tracking Wearables}

\author{
  Christian Brinkhaus\textsuperscript{1}\thanks{Corresponding author: \texttt{sw25858f@st.omu.ac.jp}} \And
  Andrew Vargo\textsuperscript{1} \And
  Hannah R.~Nolasco\textsuperscript{1} \And
  Ko Watanabe\textsuperscript{2} \AND
  Matthew Waldman\textsuperscript{3} \And
  Olivier Augereau\textsuperscript{4} \And
  Koichi Kise\textsuperscript{1} \AND
  \normalfont\rule{0pt}{2.4em}%
  \begin{tabular}[t]{@{}r@{\hspace{0.4em}}l@{}}
    \textsuperscript{1} & Graduate School of Informatics, Osaka Metropolitan University, Sakai, Japan \\
    \textsuperscript{2} & DFKI GmbH, Kaiserslautern, Germany \\
    \textsuperscript{3} & Graduate School of Media Design, Keio University, Tokyo, Japan \\
    \textsuperscript{4} & LS2N UMR CNRS 6004, Nantes Universit\'e, \'Ecole Centrale Nantes, Nantes, France \\
  \end{tabular}
}

\renewcommand{\shorttitle}{Wearable Data Beyond Screens}

\renewcommand{\headeright}{}
\renewcommand{\undertitle}{}

\date{}

\makeatletter
\renewcommand{\@toptitlebar}{\vskip 0.25in\vskip -\parskip}
\renewcommand{\@bottomtitlebar}{\vskip 0.1in\vskip -\parskip}
\makeatother

\usepackage[tt=false,type1=true]{libertine}
\usepackage[varqu]{zi4}
\usepackage[libertine]{newtxmath}
\usepackage[labelfont={bf,sf},labelsep=colon]{caption}
\makeatletter
\renewcommand{\@maketitle}{%
  \vbox{%
    \hsize\textwidth
    \linewidth\hsize
    \vskip 0.1in
    \@toptitlebar
    \centering
    {\LARGE\sffamily\bfseries \@title\par}
    \@bottomtitlebar
    \vskip 0.1in
    \def\And{%
      \end{tabular}\hfil\linebreak[0]\hfil%
      \begin{tabular}[t]{c}\sffamily\bfseries\rule{\z@}{24\p@}\ignorespaces%
    }
    \def\AND{%
      \end{tabular}\hfil\linebreak[4]\hfil%
      \begin{tabular}[t]{c}\sffamily\bfseries\rule{\z@}{24\p@}\ignorespaces%
    }
    \begin{tabular}[t]{c}\sffamily\bfseries\rule{\z@}{24\p@}\@author\end{tabular}%
  \vskip 0.3in \@minus 0.1in
  }
}
\renewcommand{\section}{\@startsection{section}{1}{\z@}%
  {-2.0ex \@plus -0.5ex \@minus -0.2ex}{1.5ex \@plus 0.3ex \@minus 0.2ex}%
  {\large\sffamily\bfseries\raggedright}}
\renewcommand{\subsection}{\@startsection{subsection}{2}{\z@}%
  {-1.8ex \@plus -0.5ex \@minus -0.2ex}{0.8ex \@plus 0.2ex}%
  {\normalsize\sffamily\bfseries\raggedright}}
\renewcommand{\subsubsection}{\@startsection{subsubsection}{3}{\z@}%
  {-1.5ex \@plus -0.5ex \@minus -0.2ex}{0.5ex \@plus 0.2ex}%
  {\normalsize\sffamily\bfseries\itshape\raggedright}}
\renewenvironment{abstract}%
  {\centerline{\large\sffamily\bfseries Abstract}\begin{quote}}%
  {\end{quote}}
\def\keywordname{{\sffamily\bfseries Keywords}}
\makeatother

\hypersetup{
pdftitle={Wearable Data Beyond Screens: A Workshop Study Exploring Data Physicalization with Health-Tracking Wearables},
pdfauthor={Christian Brinkhaus, Andrew Vargo, Hannah R. Nolasco, Ko Watanabe, Matthew Waldman, Olivier Augereau, Koichi Kise},
pdfkeywords={Data Physicalization, Design Workshop, Physiological Sensing, Wearables},
}

\begin{document}
\maketitle

\begin{abstract}
Wearable health-tracking devices generate rich personal data, yet interaction with this data remains confined almost exclusively to smartwatch and smartphone screens with methods that show only mixed success in prompting actionable behavior change. Data physicalization, which encodes data in the physical properties of an object, is a promising approach but has yet to see meaningful adoption with wearable health-tracking. To motivate this work, we reviewed the literature on physicalizations for self-tracking and found that few of them draw on data from health-tracking wearables, despite their promise for data exploration. To understand this gap, we conducted two design workshops in which 16 participants, grouped by prior wearable experience, designed their own data physicalizations. The results indicate openness to the concept in both groups. Both raised similar practical conditions, but experienced users related their interest to shortcomings of their own screen-based devices, while participants without wearable experience saw less need for it. We derive design recommendations and propose a path toward advancing data physicalization for health-tracking wearables.
\end{abstract}


\begin{figure}[!h]
  \centering
 \includegraphics[width=\textwidth]{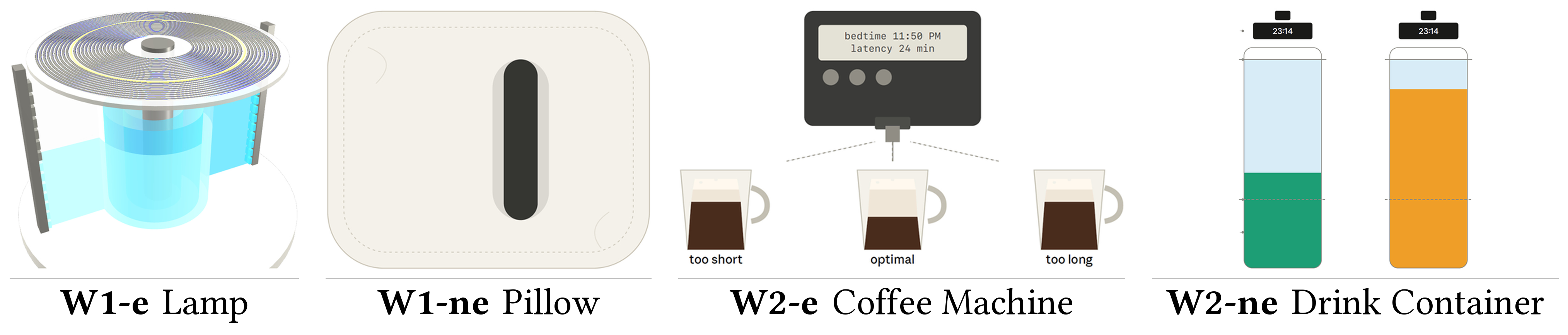}
  \caption{The four finalized design outcomes, shown from left to right: the lamp from the workshop 1 experienced group (W1-e), the pillow from the workshop 1 non-experienced group (W1-ne), the coffee machine from W2-e, and the drink container from W2-ne. Each encodes bedtime and sleep latency in a different physical property; the full encodings are given in Section~\ref{sec:desing_outcomes}.}
  \label{fig:teaser}
\end{figure}

\section{Introduction}
The availability of wearable devices has increased both in number and in variety. Health-tracking wearables, consumer devices worn on the body that passively record physiological data, such as activity, heart rate, or sleep, are becoming more prevalent and consumers can choose form factors such as watches, rings, wristbands, and eyewear~\cite{seneviratne2017wearables, ko2015consumer, mathunjwa2025sleep}. These devices enable users to accurately track health events such as their activity~\cite{germini2022accuracy, feehan2018accuracy} and sleep~\cite{ko2015consumer, mathunjwa2025sleep,dezambotti2019wearable}. In most cases, this feedback on the data is delivered through either the application of the device or the screen of the device itself. Users of such devices can become more aware of their behavior, which can lead to better decision making~\cite{danaher2018quantified}. However, this feedback is easy to ignore~\cite{wulfovich2019efficacy, pham2016notifications} and consumer grade wearables often lack customization~\cite{jarusriboonchai_customisable_2019}, so users often fail to modify their behavior~\cite{nolasco2024sleep} and create their own solutions outside of the application ecosystem~\cite{choe2014quantified,choe2017semi}. Although consumers spend a substantial amount of money on wearable devices~\cite{gartner2021wearables,idc2026wearables}, screen-based feedback is often not sufficient to motivate behavior change~\cite{patel2015behaviour,cho_2022_reflection}.

Data physicalizations offer a different route for data delivery that could be a viable option to represent physiological data. Rather than presenting data on a screen, physicalizations encode measurements in the geometry or material properties of an object, as described by~\citet{jansen2015opportunities} in 2015. Physicalizations for self-reflection already exist~\cite{bae2022making,dragicevic_data_2021} and have been shown to support habit changes~\cite{ju_bookly_2019,lee_adio_2021,sauve_loop_2020}. However, after ten years since the term was coined, data physicalizations have rarely been combined with physiological data from health-tracking wearables. This seems like a missed opportunity to combine the data richness of these devices with the potential efficacy of data physicalization. Prior work names several challenges for data physicalization, including the effort of fabricating physical representations and making them update with new data~\cite{jansen2015opportunities,djavaherpour_data_2021}. Although this lack of availability might stem from such production challenges, this study seeks to understand and clarify potential user interest in data physicalization with health-tracking wearables. 

As background, we searched the HCI and adjacent literature indexed in Scopus for data physicalizations that focus on personal self-reflection to establish where physiological data and wearable health-tracking are present. Based on our findings, we then conducted two design workshops in which groups of participants designed data physicalizations that represent sleep data. These groups were created according to previous experience with health-tracking wearables, which allowed us to examine whether the data physicalization concept resonates differently with participants who have prior experience with using screen-based feedback. Figure~\ref{fig:teaser} shows the four resulting designs.

Design workshops are an established method in data physicalization research. \citet{huron_lets_2017} developed workshop formats to make physicalization processes accessible to non-experts, and~\citet{thudt_2018_self-reflection} and~\citet{karyda2020objects} showed that constructing and imagining physicalization itself supports self-reflection on personal data. More recent work has used workshops to explore how to make design easier with toolkits~\cite{bakhtiari_clayphys_2026} and how participants in a specific demographic interact and design physicalizations~\cite{li_crafting_2025}. To the best of our knowledge, no prior work has used a design workshop to examine data physicalization for health-tracking wearable data.

In this paper, we examine the following research questions:

\begin{itemize}
\item[\textbf{RQ1:}] How do potential users perceive data physicalization as a supplement for representing data from health-tracking wearables?
\item[\textbf{RQ2:}] How does prior experience with health-tracking wearables shape openness and resonance toward data physicalizations?
\end{itemize}

Based on the answers to these research questions, we make the following three distinct contributions. First, based on the results of two design workshops, we find that prospective users, especially those with wearable experience, are open to data physicalization as a supplement to screens, though non-experienced users' interest is weaker. Second, we present a collection of design recommendations for implementing data physicalizations in this space. Finally, we propose a path toward making data physicalizations more accessible to interested users, regardless of their prior wearable experience.

\section{Background}
In this section, we first review the current state of wearable health-tracking devices and how users can leverage the data that these devices produce. We then introduce data physicalization and review the literature on its use in personal informatics and health-tracking wearables.

\subsection{Limitations of Screens for Wearables}
Currently available wearables have significant limitations for both power users and casual users invested in self-tracking, offering limited support to improve behavior~\cite{cho_2022_reflection,kang2022responsibility} to the point that users might perceive a positive change in routine that is not reflected in their measured data~\cite{nolasco2023perception}. Furthermore, misinterpretations of their data can cause confusion~\cite{patel2015behaviour, grammel2010visualization}, while notifications~\cite{pejovic2014timing, pielot2014timing} and gamification~\cite{schloemmel2021gamification, hydari2023gamification,leclerq2018gamification} can become annoying and be discouraging~\cite{wulfovich2019efficacy, leclerq2018gamification}. These issues may result in abandonment of the device after a few months~\cite{attig2020abandonment, lazar2015abandonment, choe2014quantified, clawson2015abandonment}. 

A further challenge to wearable efficacy is display size, whether on the device itself or its paired smartphone. Small screens can strain the ability of users to notice sound cues, operate interface controls, read information on a reduced scale, and manage the cognitive load of switching between features~\cite{harper_mobile_2011}. According to a systematic review by~\citet{akpinar_effect_2020}, numerous everyday contexts can trigger situationally-induced impairments in wearable users as a result of having to interact with a small screen. While this points to the value of ability-based design, or the creation of systems that can adjust and adapt to the abilities of each user~\cite{wobbrock_ability-based_2011}, it also introduces the possibility of developing alternative or supplementary modes of data representation that hinge less on the use of small, portable interfaces.

\subsection{Data Physicalization for Personal Informatics and Health-Tracking Wearables}
Data physicalization transforms data into physical objects that can be interacted with in the offline world.~\citet{jansen2015opportunities} defined the term in 2015 as "a physical artifact whose geometry or material properties encode data"~\cite{jansen2015opportunities}. Therefore, a data physicalization encodes data through its physical properties, material, and form, in contrast to wearable apps that display information on a screen. This can make the data more intuitive and informative for reflection~\cite{taher_exploring_2015,karyda_2021_narrative,karyda2020objects,stusak2015exploring}. The field sits in the intersection of data visualization, interaction with data, design, and art~\cite{bae2022making,zhao_embodied_2008,dragicevic_data_2021}. Deployments of physicalizations have been successful for data analysis, education, fostering public engagement, and self-reflection~\cite{dragicevic_data_2021,bae2022making}.

Given this potential for reflection, health-tracking wearables appear to be a natural data source for physicalizations. Health-tracking wearable data is personal and companion apps are designed for reflection~\cite{cho_2022_reflection} but have drawbacks and limitations~\cite{kang2022responsibility,patel2015behaviour}. Yet, previous surveys that examined the use cases of physicalizations and their design considerations~\cite{bae2022making,dragicevic_data_2021,hornecker_design_2023,djavaherpour_data_2021,sauve_physecology_2022,dumicic_design_2022,ranasinghe2023encoding} do not directly investigate this relationship, and it remains unclear how much work exists in the intersection of health-tracking wearables and data physicalizations. 

As health-tracking is part of personal informatics~\cite{epstein2015informatics,hoang_knowledge_2023}, we conducted a literature review oriented on PRISMA-ScR~\cite{tricco_prisma_2018,mcgowan_reporting_2020} to identify the intersection between the domains and understand the placement of health-tracking wearables in the data physicalization space. The review is not intended as an exhaustive survey of data physicalization. Its purpose is to motivate our workshop study by locating where wearable health data appears among physicalizations that people use to reflect on their own data. We therefore focus on physicalizations that encode personal data for the person using them. Besides work that directly uses health-tracking wearables, this includes adjacent personal informatics work whose approaches may be applicable.

We queried the Scopus database\footnote{\url{https://www.scopus.com/}} using a keyword search approach. The database indexes major IEEE and ACM conferences relevant to this field. We limited our search to articles written in English and restricted the search to start from 2015, as~\citet{jansen2015opportunities} coined the term data physicalization that year. Although examples of data physicalization exist before this date~\cite{stusak2014sculpture,khot2014sweatatoms,khot_understanding_2014}, we explored work published afterward to examine recent advances. PRISMA~\cite{page2020prisma} generally excludes late-breaking work and posters, but we decided to include them and iterations of the same work (e.g., a poster and a full paper) given the newness of the field and to track the development over time. We searched for ``data physicalization'' and ``physical visualization'' in British and American spelling in the title, abstract, and author keywords (full query in Appendix~\ref{app:scopus-query}).

The articles were screened using the following criteria:

\begin{enumerate}
    \item The article must introduce an artifact that satisfies the definition of a data physicalization by~\citet{jansen2015opportunities}, ``a physical artifact whose geometry or material properties encode data'', to gain insight into the data. We exclude artifacts used predominantly as interface controls rather than to convey data insight (e.g.,~\cite{kaninsky2018confronting,engert_2022_straide}), following the distinction between data physicalization and tangible user interfaces discussed by Jansen et al.~\cite{jansen2015opportunities}. We exclude work that introduces empirical guidelines rather than a physicalization itself (e.g.,~\cite{hornecker_design_2023,huron_lets_2017}).
    \item The paper must introduce and mention a distinct use case to be able to define the taxonomy, excluding papers that only introduce a concept without a use case (e.g.,~\cite{joy_just_2026, bakhtiari2024vismock}) or that present multiple physicalizations whose data domains cannot be assigned unambiguously (e.g.,~\cite{brombacher_scent_2023}).
    \item The physicalization must support self-reflection with potential for home use. We exclude art exhibitions (e.g.,~\cite{sagesser2025can,lee_2024_knitting,perovich_chemicals_2021}), public setups (e.g.,~\cite{sauve2020econundrum,daniel_cairnform_2019}), and fixed datasets (e.g.,~\cite{kreij2024data}). These physicalizations have been shown to be effective, but the primary purpose is to explore public data rather than to provide a tool for reflecting on one's own data.
    \item The mapping from data to physical form must be fixed by the design of the physicalization rather than set by the person using it. We exclude data physicalizations that are assembled from tokens whose mapping is decided by the person constructing them (e.g.,~\cite{wijers2024datachest,brombacher_weprism_2026}), and those the person renders by hand in a craft process (e.g.,~\cite{nelson_data_2026,bentvelzen2023how}). These works study how people arrive at a representation of their own experience. In this survey, we focus on physicalizations that encode data for the user.
\end{enumerate}

\begin{figure}[t!]
    \centering
    \includegraphics[width=.9\linewidth]{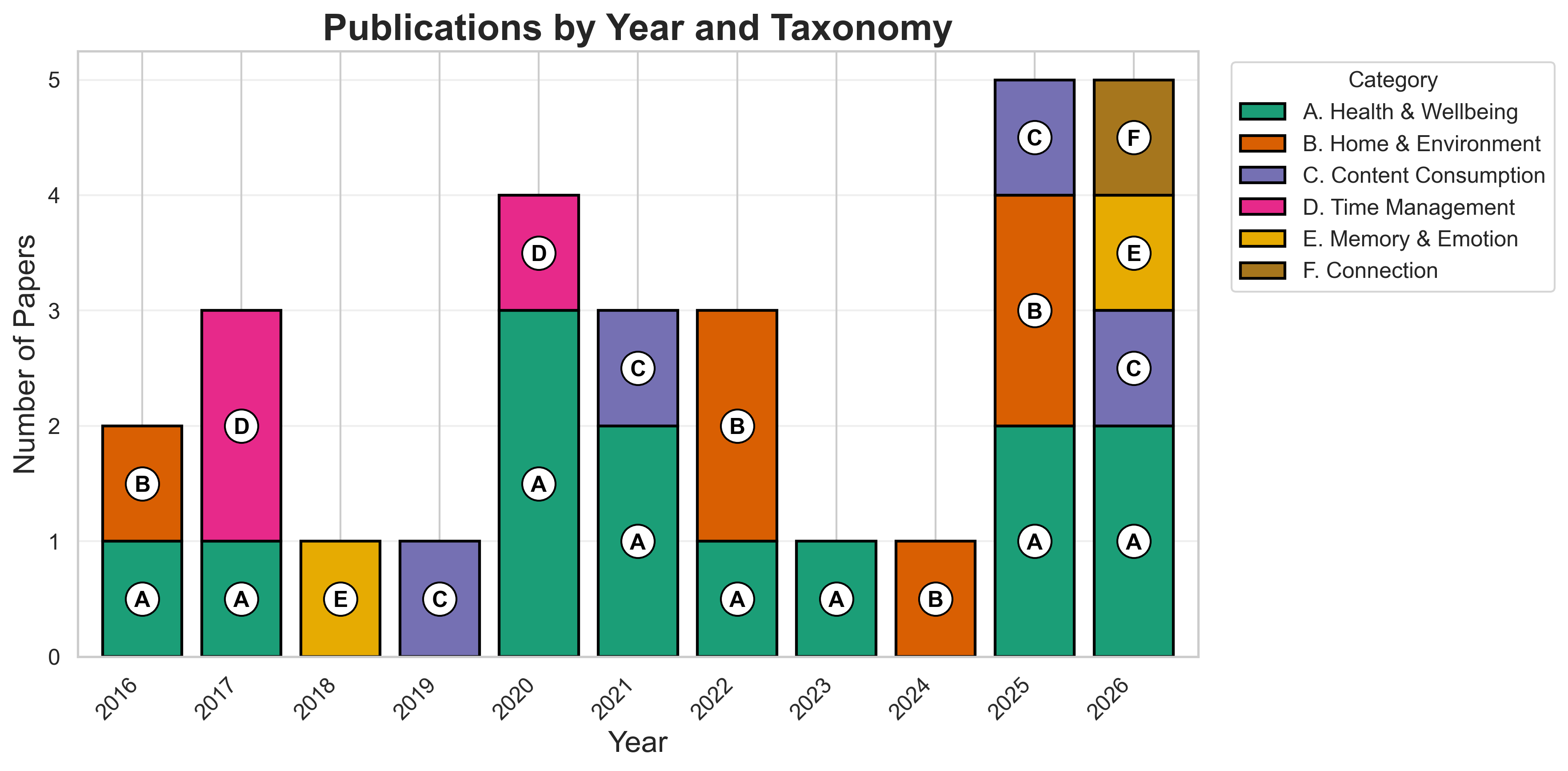}
    \caption{Number of publications in our accepted corpus of data physicalization papers from 2016 to 2026 color-coded by category of our taxonomy.}
    \label{fig:publication-year}
\end{figure}

The papers were first screened by the first author, and unclear cases were discussed with a second author until consensus was reached. After we screened the 368 papers from Scopus against our inclusion criteria, 21 papers were eligible. A shortcoming of keyword-based searches is that they may miss papers using different terminology from other research communities. To address this, we supplemented the corpus with papers from curated data physicalization repositories: two papers from \url{https://dataphys.org/} (Accessed: 2026-08-18), two papers from \url{https://sandrabae.github.io/dataphys-gallery/}~\cite{bae2022making} (Accessed: 2026-08-18), and four papers identified through the authors' knowledge of the field. In total, the result was a corpus of 29 accepted papers spanning from January 2016 to August 2026 (Fig.~\ref{fig:publication-year}, Appendix~\ref{app:prisma-flow}). 2015 was included in the search but no papers were eligible. We acknowledge that our corpus might not represent an exhaustive list of papers. However, our review serves to position our workshop study rather than to map the field as a whole. 

\begin{table}[htb!]
    \caption{The six categories of our taxonomy and the papers assigned to them.}
    \label{tab:taxonomy-table}
    \begin{tabular}{@{}p{0.20\textwidth}c p{0.34\textwidth}p{0.34\textwidth}@{}}
        \toprule
        \textbf{Category} & \textbf{N} & \textbf{Data physicalizations that\ldots} & \textbf{Citation} \\
        \midrule
        Health \& Wellbeing & 13 & represent aspects of health and activity tracking & \cite{sauve_loop_2017,sauve_loop_2020,menheere_laina_2021,wozniak_making_2021,keppel_situated_2025,bollen_bloom_2026,menheere_ivy_2020,damen_ivy_2020,zhao_crimson_2023,hu_living_2026,karlgren_designing_2022,hakkila_aesthetic_2016,ivansdottir_becoming_2025} \\
        \addlinespace
        Home \& Environment & 6 & represent household sustainability and IoT sensor data & \cite{houben_physikit_2016,stegers_ecorbis_2022,perera_eco_2024,miao_physlens_2025,muhander_demo_2022,muhander_privacycube_2025} \\
        \addlinespace
        Content Consumption & 4 & track media consumed over time & \cite{ju_bookly_2019,lee_adio_2021,zhong_investigating_2025,lim_reelee_2026} \\
        \addlinespace
        Time Management & 3 & give access to calendar and schedule data & \cite{lee_dayclo_2020,lee_quietto_2017,lee_quietto_2017b} \\
        \addlinespace
        Memory \& Emotion & 2 & materialize personal memories and emotional state & \cite{woodward_things_2018,guo_mnemonic_2026} \\
        \addlinespace
        Connection & 1 & enhance connection to sending and receipt of messages & \cite{moon_adilet_2026} \\
        \bottomrule
    \end{tabular}
\end{table}

\subsubsection{Taxonomy} 
After screening, we derived the taxonomy inductively from the included papers. The first author grouped the papers by the domain of the data being physicalized, and unclear cases were discussed with a second author until consensus was reached. We categorized the 29 papers into six categories according to the domain of the data being physicalized to obtain an overview of the field. The two largest categories are Health \& Wellbeing (N=13) and Home \& Environment (N=6). \textbf{Health \& Wellbeing} focuses on supporting health and fitness tracking, including physicalizations for activity monitoring~\cite{sauve_loop_2017,sauve_loop_2020,menheere_laina_2021,wozniak_making_2021,keppel_situated_2025,bollen_bloom_2026}, office wellbeing~\cite{menheere_ivy_2020,damen_ivy_2020,zhao_crimson_2023}, sedentary behavior in older adults~\cite{hu_living_2026}, menstruation tracking~\cite{ivansdottir_becoming_2025} and sleep~\cite{karlgren_designing_2022,hakkila_aesthetic_2016}. \textbf{Home \& Environment} includes systems that support household sustainability~\cite{stegers_ecorbis_2022,perera_eco_2024}, understanding of IoT sensor data, such as humidity and temperature~\cite{houben_physikit_2016,miao_physlens_2025}, and privacy awareness in smart homes~\cite{muhander_demo_2022,muhander_privacycube_2025}. The complete classification and descriptions are given in Table~\ref{tab:taxonomy-table}. 

\subsubsection{Study Characteristics and Institutional Concentration}
Among the 29 papers, 17 report performing field deployments, eight present a prototype without deployment, three report semi-controlled lab studies, and one reports a design workshop. The field studies lasted for short periods of time between one and 60 days (M = 24.35, SD = 18.61) and had a low number of consent-granting participants from one to 24 (M = 9.06, SD = 6.38). The three lab studies were short duration events, ranging from 20 to 30 minutes (M = 23.33, SD = 5.77) with 3 to 36 participants (M = 18.33, SD = 16.62).

The first-author affiliations show institutional concentration: Ulsan National Institute of Science \& Technology (UNIST) (7/29;~\cite{moon_adilet_2026,ju_bookly_2019,lee_adio_2021,lim_reelee_2026,lee_quietto_2017,lee_quietto_2017b,lee_dayclo_2020}) and TU Eindhoven (6/29;~\cite{menheere_laina_2021,menheere_ivy_2020,damen_ivy_2020,sauve_loop_2017,stegers_ecorbis_2022,miao_physlens_2025}) lead the field, together accounting for nearly half of the corpus. Cardiff University contributed three papers (\cite{muhander_privacycube_2025,muhander_demo_2022,perera_eco_2024}). Thirteen papers are scattered across institutions that publish one paper each. Affiliations are taken as recorded in Scopus at the time of publication and therefore reflect where an author was based when the work appeared.

\subsubsection{Network Graph} 
To understand how the field is connected, we created a network graph. To access references and citations, we used the Semantic Scholar\footnote{\url{https://www.semanticscholar.org/}}~\cite{kinney2023semantic} and OpenCitations\footnote{\url{https://opencitations.net/}} APIs in Python and processed the results with NetworkX~\cite{aric_exploring_2008}. We computed the node positions in Gephi~\cite{bastian_gephi_2009} using the Force Atlas 2 algorithm and adjusted them slightly by hand for better readability. We then rendered the network graph using Matplotlib~\cite{hunter_matplotlib_2007}. The code for the API calls, graph layout and styling were written with support from Claude Opus 5 using author-written prompts with iterative revision instructions. We verified the results for completeness.

\begin{figure}[t!]
    \centering
    \includegraphics[width=\linewidth]{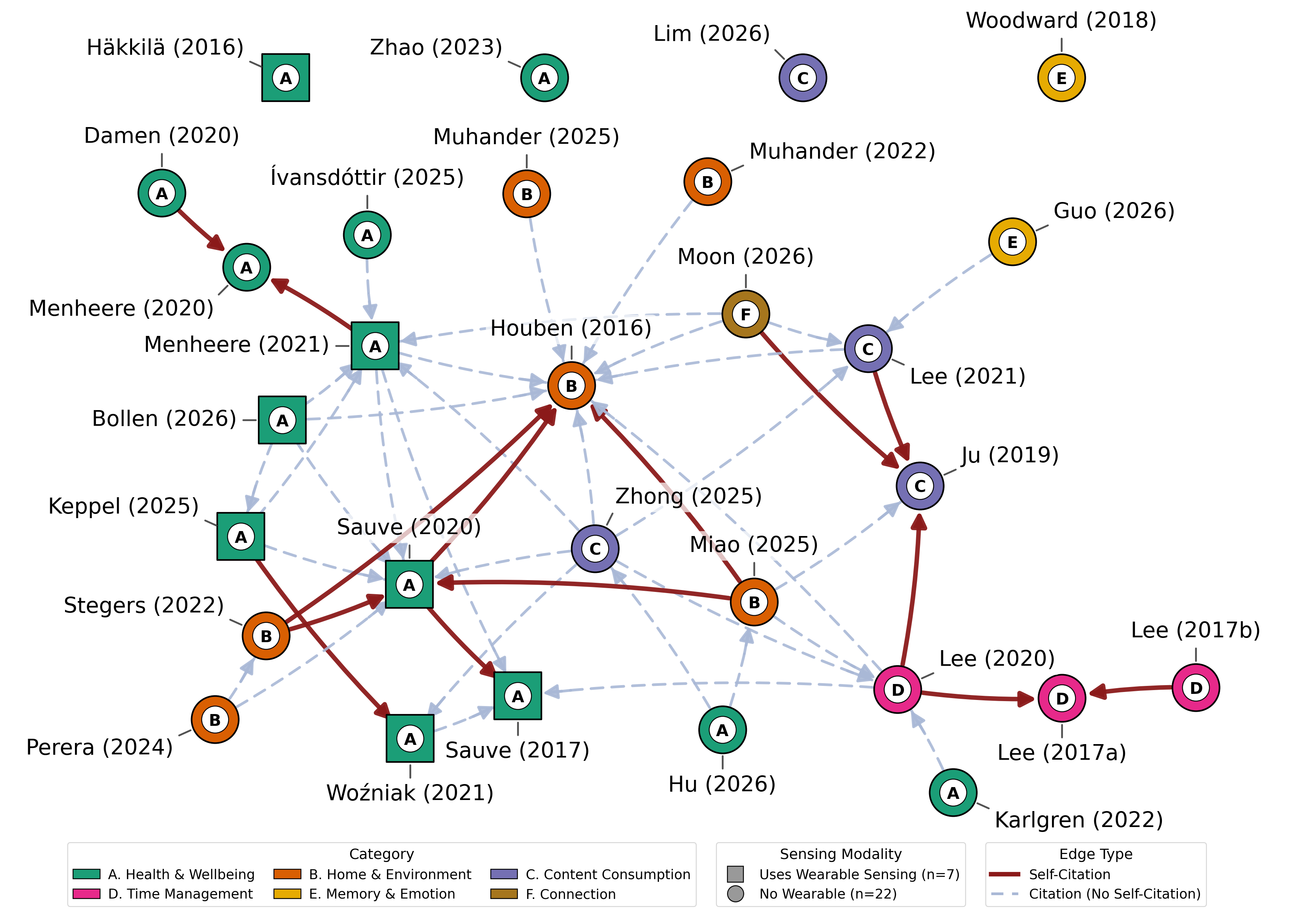}
    \caption{Network graph of the publications. The node color and the letter inside each node represent the category of the taxonomy, the edge color and style indicate whether an edge is a self-citation, and a square node shape represents a paper using wearables as a data source. Lee (2017a) refers to~\cite{lee_quietto_2017} and Lee (2017b) to~\cite{lee_quietto_2017b}.}
\label{fig:network-graph}
\end{figure}

The citation network (Fig.~\ref{fig:network-graph}) is concentrated. Four papers are isolates\footnote{An isolate is a node (here a paper) without connections.}~\cite{hakkila_aesthetic_2016,zhao_crimson_2023,woodward_things_2018,lim_reelee_2026}. Three publications are responsible for nearly half of all in-corpus citations (23 of 47 edges; Houben (2016)~\cite{houben_physikit_2016}: 11 citations, Sauve (2020)~\cite{sauve_loop_2020}: 7 citations, Menheere (2021)~\cite{menheere_laina_2021}: 5 citations). Only 5 of these 23 are self-citations, so these three papers are cited across the corpus rather than by their own authors. Across the whole network, self-citation accounts for 14 of the 47 edges. Removing these edges fragments the network from five components\footnote{A component is a group of nodes that can be reached from one another following either edge direction.} to nine and increases the isolate count from four to eight. Within our corpus, the network is therefore held together by a small number of author groups, which converges with the institutional concentration reported above.

\subsubsection{Positioning Health-Tracking Wearables in Data Physicalization} 
Our background review raises several questions about how data physicalization for personal informatics has developed. Even after ten years, there is no clear path for data physicalization in any user-centric domain. Related studies often do not build on each other, but rather perform individual evaluations of prototypes, as seen in the prominence of two universities and the network graph (Fig.~\ref{fig:network-graph}). If the prototype is deployed for testing, the studies only run for a limited time with low participant counts. This raises the question of how the HCI community can advance this data delivery technique so that it can become useful for society. 

In this paper, we explore data physicalizations in relation to data from health-tracking wearables. The Health \& Wellbeing category is the most widely published topic, but physicalizations for health-tracking wearables are rare within our corpus. Only seven of the papers in this category draw on wearable data. Six visualize activity data~\cite{sauve_loop_2017,sauve_loop_2020,menheere_laina_2021,wozniak_making_2021,keppel_situated_2025,bollen_bloom_2026}, and the one exception physicalizes sleep data from the Oura Ring\footnote{\url{https://ouraring.com/}}, which remains an undeployed prototype~\cite{hakkila_aesthetic_2016}. 

Before we address practical development questions, we need to consider the desirability of these physicalizations. If few users are interested in integrating health-tracking data into data physicalizations, the entire endeavor may be moot and the lack of movement from prototype to real-world product may simply reflect a lack of desire or perceived need for the concept in the first place. Therefore, we embarked upon a design workshop to understand how potential users view the concept. 

\section{Methods}
To understand how data physicalization resonates with people, we adopted an exploratory and qualitative approach. We conducted two equivalent design workshops, held on different days, to create a collaborative space for participants to design a data physicalization that visualizes sleep data. In each workshop, participants were divided into two groups based on their prior experience with health-tracking wearables to explore whether prior familiarity with wearable data influences opinions on data physicalization. The study was approved by the research ethics committee of the Graduate School of Informatics, Osaka Metropolitan University. Informed consent was obtained from all participants before the workshops.

The workshops were held exclusively in English. They were facilitated by two researchers, an associate professor and a doctoral student. The associate professor is a native English speaker. The doctoral student is a native German speaker with fluent English. 

\subsection{Participants}
\begin{table}[htb!]
\centering
\caption{Overview of the participants grouping in the workshops, experience level with health-tracking wearables, participant's ID and demographics. The first workshop is abbreviated with W1, and the second with W2. Participant IDs were assigned at registration. Three registered participants did not take part even though registered.}
\label{tab:demographics}
\small\setlength{\tabcolsep}{3pt}
\begin{tabular}{llllll>{\raggedright\arraybackslash}p{3.2cm}}
\toprule
Workshop & Experience Group & ID   & Gender     & Age               & Nationality & Employment/\allowbreak Student Status \\ \midrule
W1       & experienced      & dw1  & Male       & 25                & French      & Graduate Student          \\
W1       & experienced      & dw9  & Male       & 26                & Chinese     & Undergraduate Student     \\
W1       & experienced      & dw10 & Male       & 23                & French      & Graduate Student          \\ \cmidrule{2-7} 
W1       & non-experienced  & dw2  & Male       & 22                & French      & Graduate Student          \\
W1       & non-experienced  & dw3  & Male       & 23                & French      & Graduate Student          \\
W1       & non-experienced  & dw5  & Male       & Not Stated        & Japanese    & Working                   \\
W1       & non-experienced  & dw17 & Non-Binary & 27                & French      & Working                   \\
W1       & non-experienced  & dw19 & Female     & 22                & Chinese     & Undergraduate Student     \\ 
\midrule
\midrule
W2       & experienced      & dw4  & Male       & 22                & Chinese     & Graduate Student          \\
W2       & experienced      & dw6  & Female     & 23                & Norwegian   & Graduate Student          \\
W2       & experienced      & dw8  & Male       & 29                & Japanese    & Graduate Student          \\
W2       & experienced      & dw16 & Male       & 22                & Japanese    & Undergraduate Student     \\ \cmidrule{2-7} 
W2       & non-experienced  & dw11 & Male       & 36                & Danish      & Working                   \\
W2       & non-experienced  & dw13 & Male       & 28                & Slovene     & Undergraduate Student     \\
W2       & non-experienced  & dw14 & Male       & 25                & French      & Graduate Student          \\
W2       & non-experienced  & dw15 & Male       & 23                & French      & Graduate Student          \\ 
\bottomrule
\end{tabular}
\end{table}

We recruited participants for the design workshop through institutional channels with calls for participation in English. Once recruited, participants completed a pre-survey, which included questions about demographics, design expertise, and experience with Large Language Models (LLMs) and wearables. In total, we recruited 16 participants. Thirteen identified as male, two as female, and one as non-binary, between the ages of 22 and 36 (M = 25.07, SD = 3.81; one participant preferred not to state their age). The participants came from six different countries. Nine participants were pursuing a master's degree, four were undergraduate students, and three were working professionals. The complete demographic overview is shown in Table~\ref{tab:demographics}.

\begin{figure}
    \centering
    \includegraphics[width=\linewidth]{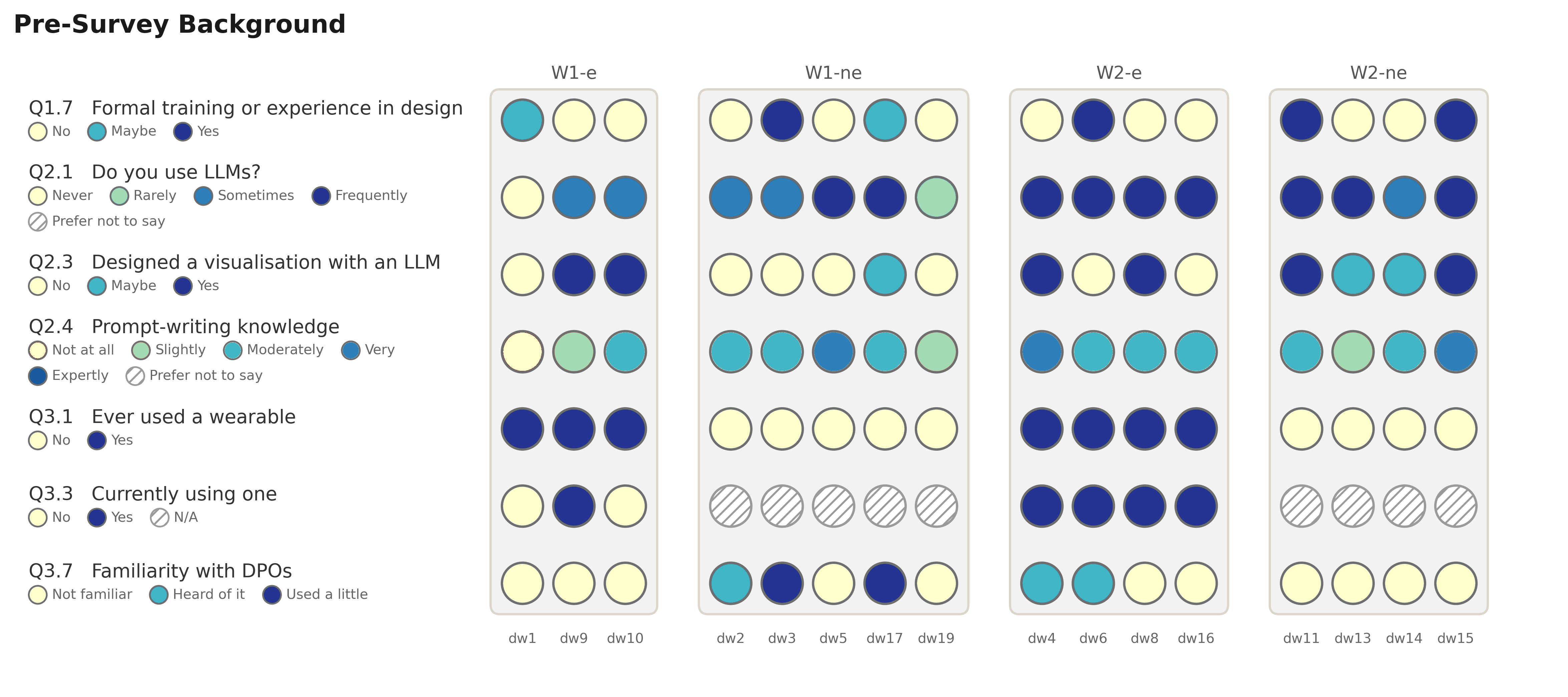}
    \caption{Answers to the pre-survey for all 16 participants: Q1.7 "Do you have any formal training, experience, or working experience in design?"; Q2.1 "Do you use Large Language Models (LLMs)?"; Q2.3 "Have you ever designed a visualization (e.g. figure, poster, artwork, 3D printing object) with the help of an LLM?"; Q2.4 "How would you rate your knowledge for writing effective prompts with LLMs?"; Q3.1 "Have you ever used a health-tracking wearable?"; Q3.3 "Are you currently using a health-tracking wearable?"; and Q3.7 "Are you familiar with Data Physicalization Objects (DPO)?". Each row represents one question, whereas each column represents one participant. Workshop 1 (W1) and workshop 2 (W2) are appended with -e or -ne to refer to experienced or non-experienced groups.}
    \label{fig:pre-survey}
\end{figure}

We plotted Fig.~\ref{fig:pre-survey} with Matplotlib~\cite{hunter_matplotlib_2007}. Figure styling was implemented with support from Claude Opus 5 through author-written prompts and iterative refinement. The resulting figure was checked against the original data to ensure that all information was represented correctly. Four participants reported having formal design training, two answered "maybe," and ten reported having no formal design training. Nine participants reported using LLMs frequently, five sometimes, one rarely, and one never. Most of the participants reported using LLMs for productivity and research. When asked whether they had previously designed a visualization with the help of an LLM, six answered yes, three answered maybe, and seven answered no. As shown in Fig.~\ref{fig:pre-survey}, there is a good balance between the groups for design knowledge and LLM experience.

Seven participants had experience with wearables and nine had no experience. Groups were assigned based on self-reported wearable use in the pre-survey. \textit{dw17} and \textit{dw15} answered yes to having previously used a wearable in the pre-survey, but later clarified that this was a misunderstanding, so we corrected their answers and grouped them accordingly. Five of the seven experienced participants were still actively using their device at the time of the study. Participant \textit{dw10} stopped using their device after the wristband broke, and \textit{dw1} had used the device over the course of a previous non-related experiment. Two participants reported having heard of and used data physicalizations before, three had heard of them but had not used them, and the remaining eleven were unaware of the concept. The complete questions and answers are shown in Fig.~\ref{fig:pre-survey}.

\subsection{Procedures}
\begin{figure}
    \centering
    \includegraphics[width=\linewidth]{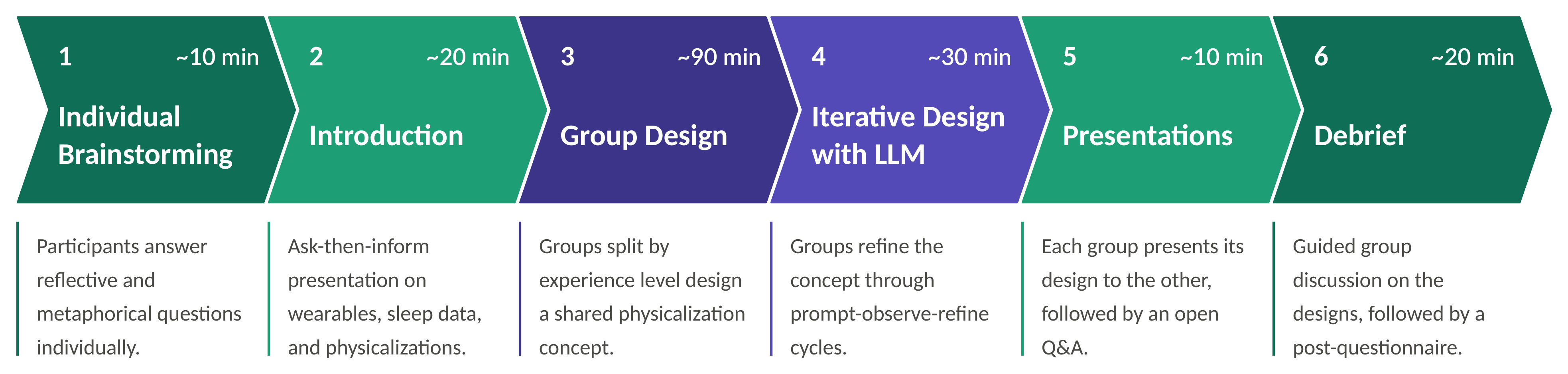}
    \caption{The six phases of the design workshop. Participants completed Phase 1 and 2 individually, whereas Phases 3 and 4 were conducted in two groups split by prior experience with health-tracking wearables. In Phase 5 and 6 participants came back together in one group.}
    \label{fig:workshop-phases}
\end{figure}

Figure~\ref{fig:workshop-phases} shows a summary of the six phases of the workshop. The workshop contents and phases were iteratively prototyped with a focus on concepts that are easily understandable for a wide range of participants. The workshop was held on two Sundays with the same structure to accommodate varying availability and took place in the same room on the university campus. Participants were asked to design a data physicalization visualizing sleep data limited to two features: bedtime (the time when lying down in bed) and sleep latency (time it takes to fall asleep after lying in bed). We chose these two features to give participants clear and definable goals. Both workshops lasted around three hours and participants were provided with remuneration in the form of a 1000 Yen (ca. 6 USD) Amazon Gift Card. Participants could withdraw at any time of the study without any penalty.

\textbf{Phase 1 - Individual Brainstorming.} Participants individually answered a series of reflective and metaphorical questions~(Appendix~\ref{app:workshop-materials}) to surface their own associations to reduce anchoring and create their own idea~\cite{diehl_productivity_1987} before the group design in Phase 3. They were asked to write their answers into personal notebooks that were handed out at the beginning. Reflective questions drew on personal experience with sleep, while metaphorical questions asked participants to map a concept onto an abstract symbolic form (e.g., imagining a good night's sleep as a color). The participants had 30 seconds per metaphorical question and up to two minutes per reflective question. Time was limited to get spontaneous answers from the participants.

\textbf{Phase 2 - Introduction.} We introduced the concepts of wearables, sleep tracking, and data physicalization in an ask-then-inform format, narrowing from wearables in general, through what they measure and how they display it, to a definition and examples of existing data physicalizations. Each topic was preceded by a question the participants answered before the corresponding material was shown~(Appendix~\ref{app:workshop-materials}). Again, participants had around two minutes to answer each question in their notebook.

\textbf{Phase 3 - Group Design.} Participants developed a shared design concept for a data physicalization showing bedtime and sleep latency. The two groups formed by experience level with health-tracking wearables worked separately divided by a room divider. The task was to design a physicalization for a non-profit tech organization that can be placed in the bed- or living room~(Appendix~\ref{app:workshop-materials}). Participants were told not to worry about data collection or technical feasibility and could create notes or sketches as a final product. Each group had post-its, blank sheets of paper, ball pens, felt tip pens, and a whiteboard. We provided sample sleep data from the Oura Ring\footnote{\url{https://ouraring.com/}} to lower the barrier to entry in the design phase~\cite{huron_lets_2017}.

\textbf{Phase 4 - Iterative Design with LLM.} Based on their ideas from Phase 3, the groups used an LLM (Claude Sonnet 5 or Claude Opus 4.8) to iteratively refine and create visualizations of their concepts over approximately 30 minutes. LLMs have been shown to be a useful tool in design~\cite{wang2025ideation,xu2025brainstorming,chen2025collaboration}, offering support to our workshop participants to polish their concepts from Phase 3. We added this phase to give groups with little design experience a tool to develop and visualize their concepts. Participants collaboratively wrote prompts as a group and facilitators helped with phrasing to reduce possible variance in differing knowledge of prompting, sending each prompt once the group came to consensus on its contents. Facilitators were limited to assisting with phrasing and clarity of meaning. This was especially important given the multilingual and multicultural composition of the groups. Each iteration followed a prompt-observe-refine cycle, where participants had the freedom to reject the idea and steer the output as they saw fit.

\textbf{Phase 5 - Presentations.} We removed the room divider and each group gave a five minute presentation to explain their design and thought process, followed by an open Q\&A session where participants and facilitators could ask questions.

\textbf{Phase 6 - Debrief.} In a semi-structured group discussion, participants reflected on both designs and on data physicalization more broadly, discussing whether they would use either group's design, what they would change, and what other wearable data they might want physicalized. 
 
Phases 5 and 6 were audio recorded. The informed consent obtained before the workshop covered the audio recording. After the debrief, each participant completed a post-survey rating their likelihood of using their own group's design, its potential to support behavior change, and its attractiveness, along with their interest in designing or buying a data physicalization and whether it would make wearable data more useful.

\subsection{Data Collection and Analysis}
Across all six phases, we collected qualitative data. The personal notebooks handed out to each participant were collected at the end of the session. Participants could redact anything they did not want included in the analysis. The notebooks contained the answers to Phases 1 and 2, as well as personal notes taken throughout the other phases. We also collected the group notes and sketches produced in Phases 3 and 4, together with the prompts written by each group and the corresponding LLM outputs from Phase 4. All handwritten material was digitized and anonymized before further analysis. The audio recordings from Phase 5 and Phase 6 were transcribed with MacWhisper\footnote{\url{https://www.macwhisper.com/}}, an on-device transcription software. In addition, we collected responses from the pre- and post-surveys.

We analyze notebooks, group notes and sketches, LLM prompts and outputs, transcripts, and open-ended survey responses using codebook thematic analysis~\cite{braun2021one}, following Braun and Clarke's approach~\cite{braun_using_2006}, as applied in previous HCI~\cite{bowman_using_2023} and design research~\cite{lin_using_2019}. The material was organized in MAXQDA 26.3.0. Three coders were involved: the two facilitators of the workshops and a post-doctoral researcher who was not involved in running the workshops. All three coders are researchers working with health-tracking wearables and have extensive experience with analyzing human-device relationships. 

The coders first independently coded the materials, identifying segments related to how participants perceive sleep and wearables, which choices informed the design of the data physicalizations and what challenges they encountered while designing. The three coders then met to discuss their codes and unify the codebook. From this codebook, the coders developed overarching themes, which were discussed over twelve iterations of creating and summarizing codes and themes, resulting in the presented version. The codebook can be found in Appendix~\ref{app:codebook}. The post-survey Likert-scale questions were statistically analyzed with two-tailed Mann-Whitney U tests~\cite{mann_test_1947,nachar_mann-whitney_2008} and Benjamini-Hochberg correction~\cite{benjamini_controlling_1995}.

\section{Design Outcomes}
\label{sec:desing_outcomes}
This section presents the design outcomes for each group in Phase 3, how the design evolved, and how they used the LLM in Phase 4 to iterate toward their final design. During Phase 3, participants had no access to the LLM. This restriction was taken to first surface the groups' own ideas. As a result, the core design concepts presented in this section originated during the group design phase, before any LLM involvement, and in Phase 4 it was mainly used to refine and visualize the concepts the participants had already formed. We will abbreviate workshop 1 (W1) and workshop 2 (W2), and append -e or -ne to refer to experienced or non-experienced groups.

Its role varied between groups. W2-e chose their final concept only after visualizing all four ideas with the LLM, and W1-ne worked with the model's own design before returning to their initial idea. We present the final sketches from Phase 3 alongside the matching finalized designs from Phase 4. The participants could freely choose between Claude Opus and Claude Sonnet. W1-e and W2-ne used Claude Opus, while W1-ne and W2-e used Claude Sonnet. The groups also differed in their prior LLM use (Fig.~\ref{fig:pre-survey}). The full list of LLM prompts is in Appendix~\ref{app:llm-prompts}. Table~\ref{tab:design-outcomes} gives an overview of the four designs.

\begin{table}[htb!]
\centering
\caption{The design outcomes of the four groups and their encodings for bedtime and sleep latency. Workshop 1 (W1) and workshop 2 (W2) are appended with -e or -ne to refer to experienced or non-experienced groups.}
\label{tab:design-outcomes}
\begin{tabular}{@{}p{0.07\linewidth}p{0.20\linewidth}p{0.28\linewidth}p{0.32\linewidth}@{}}
\toprule
\textbf{Group} & \textbf{Concept} & \textbf{Bedtime encoding} & \textbf{Sleep latency encoding} \\
\midrule
W1-e & Lamp (Fig.~\ref{fig:w1e-design}) & Yellow ring on the cap and diameter of flexible glass; the wider the cylinder, the earlier the bedtime & Height of the blue light of the flexible glass \\
\addlinespace
W1-ne & Pillow (Fig.~\ref{fig:w1n-design}) & Position of a black bar, left being early and right being late & Thickness of the bar; the thinner the bar, the lower the sleep latency  \\
\addlinespace
W2-e & Coffee Machine (Fig.~\ref{fig:w2e-coffee}) & Numeric e-ink display & Ratio of coffee to milk alongside the numeric value \\
\addlinespace
W2-ne & Drink Container (Fig.~\ref{fig:w2ne-design}) & Displayed on the bottle cap & Height of the colored portion of the bottle \\
\bottomrule
\end{tabular}
\end{table}

\subsection{Workshop 1}
\subsubsection{Experienced Group}

\begin{figure}[htb!]
    \centering
    \includegraphics[width=0.48\linewidth]{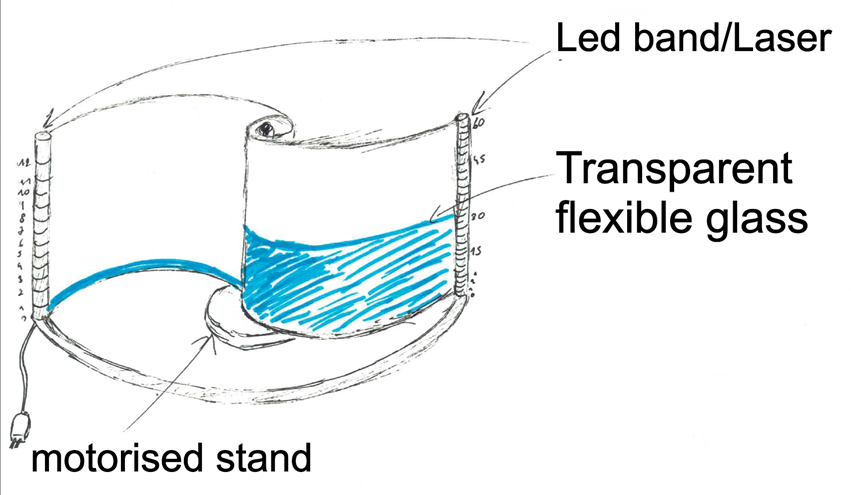}
    \hfill
    \includegraphics[width=0.48\linewidth]{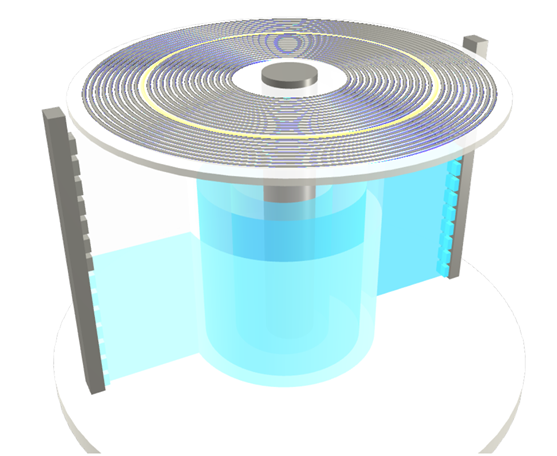}
    \caption{The design of the workshop 1 experienced (W1-e) group: the hand-drawn concept from Phase 3 (left) and rendered version with Claude Opus (right). The yellow ring and how far the flexible glass middle section is unrolled show the bedtime. The sleep latency is encoded by the height of the blue light.}
    \label{fig:w1e-design}
\end{figure}

In Phase 3 W1-e sketched a lamp. To encode bedtime, the middle section made from flexible glass is rolled and unrolled from the motorized stand corresponding to the yellow ring on the cap; the wider the cylinder, the earlier the bedtime. The height of the blue light read against the hours and minutes markings shows the sleep latency.

As an initial input to Claude Opus, they used their sketch and a textual description to create a 3D representation. The first output was described as \textit{"physically impossible"} and rejected. In the next prompt they moved to a 2D representation to describe their concept more easily and then returned to a 3D representation totaling five prompts before they accepted the result (Fig.~\ref{fig:w1e-design}).

\subsubsection{Non-Experienced Group}
\begin{figure}[htb!]
    \centering
    \includegraphics[width=0.48\linewidth]{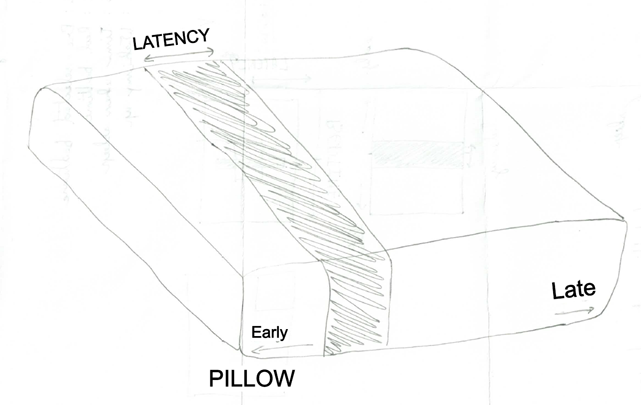}
    \hfill
    \includegraphics[width=0.48\linewidth]{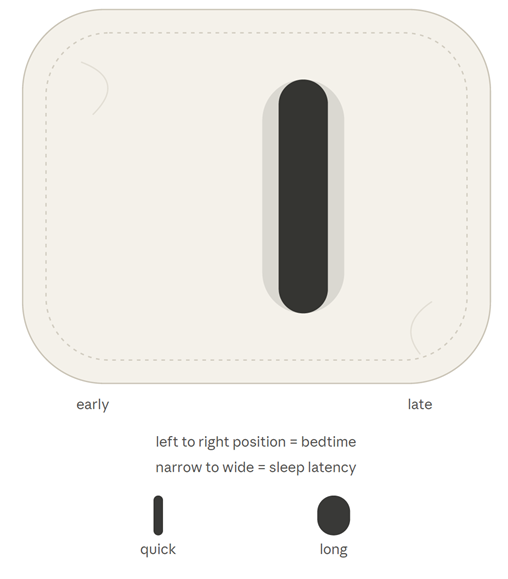}
    \caption{The design of the workshop 1 non-experienced (W1-ne) group: the hand-drawn concept from Phase 3 (left) and the version produced with Claude Sonnet (right). The position and thickness of the black bar encodes bedtime and sleep latency respectively.}
    \label{fig:w1n-design}
\end{figure}

In Phase 3 W1-ne designed a pillow that encodes bedtime through the position of a black bar; left shows earlier bedtime, right later. Sleep latency is encoded by the thickness of the bar; a thinner stripe shows lower sleep latency.

The group started with a general prompt asking Claude Sonnet \textit{"to design a physical object that shows/represents nightly bedtime and sleep latency"}. The group rejected the resulting visualization. After three prompts on the LLM's design, the group steered the design back to their initial sketch idea from Phase 3. In total, they used four prompts (Fig.~\ref{fig:w1n-design}).

\subsection{Workshop 2}
\subsubsection{Experienced Group}
\begin{figure}[htb!]
    \centering
    \includegraphics[width=0.48\linewidth]{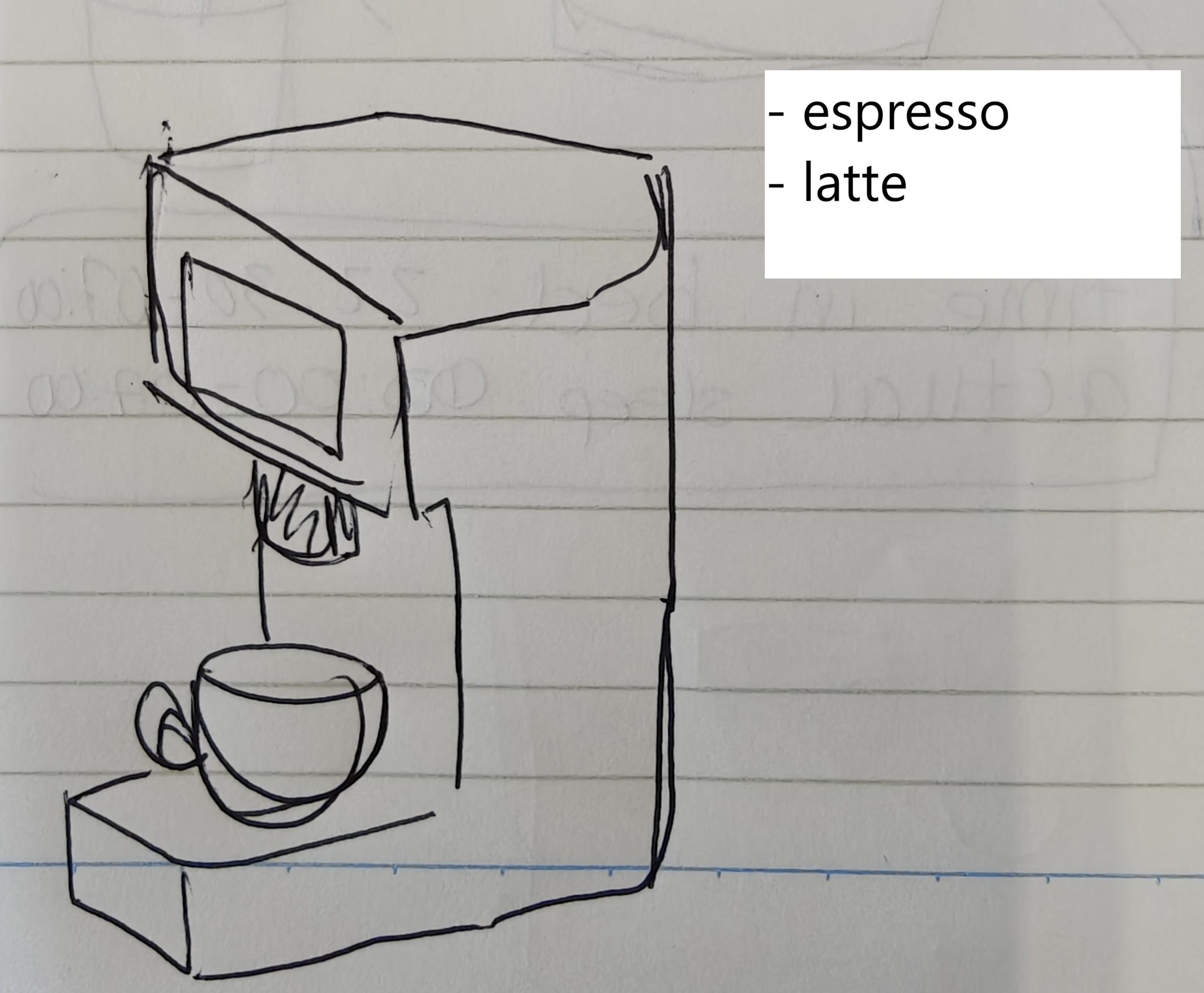}
    \hfill
    \includegraphics[width=0.48\linewidth]{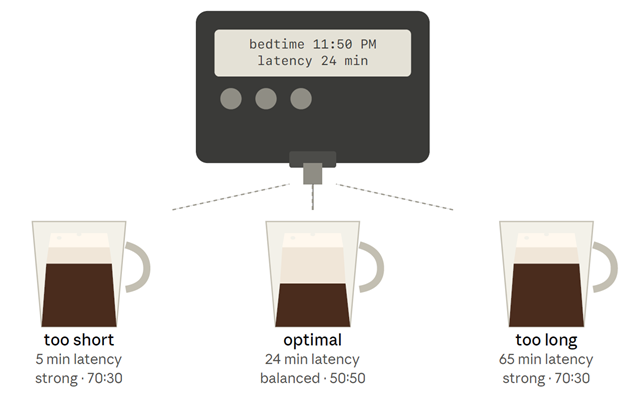}
    \caption{The coffee machine concept from the W2 experienced (W2-e) group: the hand-drawn sketch from Phase 3 (left) and the version produced with Claude Sonnet (right). The ratio of coffee to milk varies with sleep latency and the bedtime is shown numerically on the e-ink display.}
    \label{fig:w2e-coffee}
\end{figure}

W2-e did not converge on a single concept during Phase 3. Each of the four participants developed their own idea and discussed them in the group. In Phase 4 they created a visualization of all four concepts using two prompts for the first concept and a single prompt each for the remaining concepts to Claude Sonnet including a textual description of their idea from Phase 3.

After voting, they came to a consensus to refine and present a coffee machine that mixes the coffee and milk ratio according to sleep latency. Bedtime is shown numerically on an e-ink screen (Fig.~\ref{fig:w2e-coffee}).

\subsubsection{Non-Experienced Group}
\begin{figure}[htb!]
    \centering
    \includegraphics[width=0.48\linewidth]{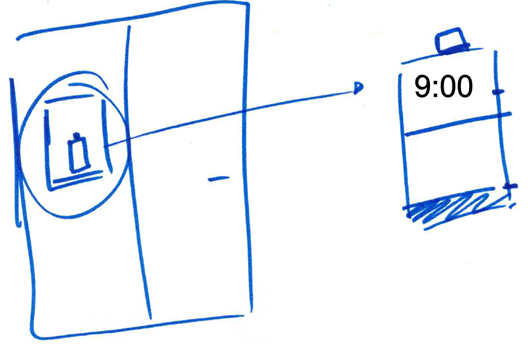}
    \hfill
    \includegraphics[width=0.48\linewidth]{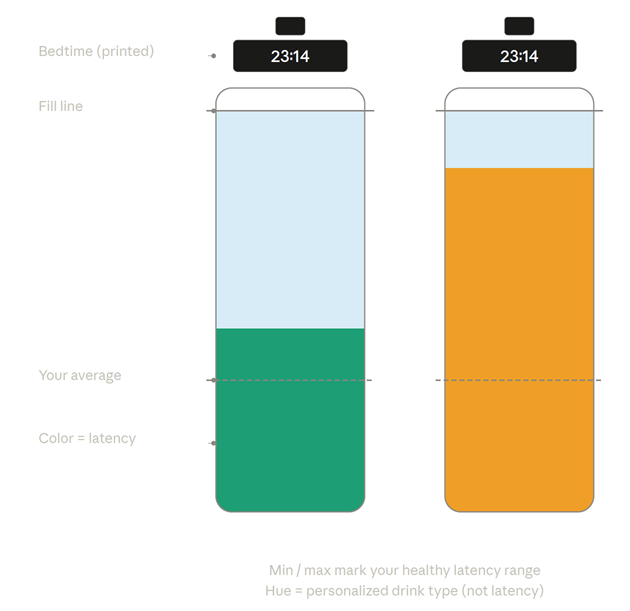}
    \caption{The design of the W2 non-experienced (W2-ne) group: the hand-drawn concept from Phase 3 (left) and the version produced with Claude Opus (right). The bedtime is printed on the bottle cap and the sleep latency is encoded by the height of the colored portion of the bottle.}
    \label{fig:w2ne-design}
\end{figure}

W2-ne designed a personalized drink container. Bedtime is displayed on the bottle cap, while sleep latency is encoded by the height of the colored portion of the bottle marked with reference lines showing the user's average, a minimum and maximum mark indicating healthy latency range. The hue itself does not encode any value, but corresponds to the personalized drink type.

As an initial input to Claude Opus, the group used their sketch from Phase 3 and a short textual explanation. They made smaller changes across two prompts, arriving at the final version (Fig.~\ref{fig:w2ne-design}). 

\section{Findings}
In this section, we present our findings from the thematic coding and reveal participants' expectations of wearables, the desirable modes of interaction with data physicalizations, the challenges in designing them, and their expressive and extensive design vocabulary. The complete codebook can be found in Appendix~\ref{app:codebook}. Lastly, we present the post-survey results. When quoting participants, we append \textit{-e} or \textit{-ne} to the participant ID to indicate whether they were in the experienced or non-experienced group (e.g., \textit{dw1-e}).

\subsection{Tension Between Individual Preference and the Output of Health-Tracking Devices}
\subsubsection{Unmeasurable Experience Most Important for Good Sleep} 
\textbf{Subjective and psychological factors matter most for good sleep.} dw4-e wrote that a \textit{"good mental condition"} was needed. dw6-e described a concrete strategy to \textit{"journal before bed"} to clear their mind. Others noted that a comfortable sleeping environment is important, dw3-ne describing \textit{"a quiet room, [and] a comfortable bed"} and dw17-ne \textit{"a good futon"}. The participants identified features that wearables cannot measure as the most important for good sleep.

\subsubsection{Physiological Measurements Tracking Wants and Needs}
\textbf{Tracking sleep and activity.} Regarding sleep, participants were interested in tracking deep sleep and sleep cycles, total duration, and sleep interruptions (dw3-ne, dw11-ne) to obtain \textit{"an objective POV on my sleep quality"} (dw1-e). For activity tracking, participants found that heart rate was the most important (dw1-e, dw2-ne, and dw6-e), along with movement, steps, and speed. dw5-ne wanted GPS to \textit{"check the location without internet"} while hiking, making it \textit{"safer"}, giving the wearable a direct use.

\subsubsection{Personal Expectations of Design in Wearables}
\textbf{Wish for customization of data presentation and processing.} In the pre-survey, five participants named the customizable presentation of the data as a factor that would drive them to buy a new wearable, and seven would try one if the data processing were customizable. Current systems lack personalization, making users wish for more flexibility.
 
\textbf{Wearable as a passive, unobtrusive everyday object.} Participants defined a wearable as something \textit{"someone can wear throughout their daily life"} (dw2-ne) that \textit{"will not affect my daily life activity"} (dw4-e) and is \textit{"small, light, and unobtrusive"} (dw16-e).

\subsection{Desirable Modes of Interaction}
\subsubsection{Data Easily Interpretable but Visually Abstract}
\textbf{Data needs to be legible at a glance.} During the presentation of the pillow, dw3-ne explained that a user needs to be able to \textit{"gauge pretty easily if they had a longer or short latency and if they went to bed earlier or later than usual"}, pointing to the amount of effort required to read the data.

\textbf{Data should not be directly visually represented, but experienced.} dw3-ne described the pillow's sleep latency encoding as something \textit{"more relative"}. dw8-e went further, stating that the coffee machine is designed to present the encoding through experience, rather than giving an explicit explanation.

\subsubsection{Data Physicalization as a Tool to Improve and Motivate Change}
\textbf{Data physicalization confronts users with their sleep quality.} A data physicalization is something you are \textit{"forced to face"} (dw1-e) first thing in the morning. dw10-e stated that they will subconsciously see the physicalization even if they do not want to and ask themselves \textit{"maybe you should sleep early tonight"} (dw10-e), making it easier to reflect and nudge behavior change.
 
\textbf{Tension between positive and negative reinforcement.} The groups frequently designed their object to respond differently to good and bad sleep. The lamp was described as something that is \textit{"getting more beautiful, the more we do something"} (dw1-e) to reward good sleep, while the coffee machine mixes a drink the user does not like for bad sleep quality. dw6-e argued against the incentive structure of the coffee machine, stating that they do not want to be punished for bad sleep, but getting served strong coffee is still \textit{"kind of helpful"} (dw6-e).
 
\textbf{Data physicalization as a behavior change tool.} dw1-e connected the object to an existing aspiration, wanting \textit{"to make my 10,000 step to have that light being beautiful when I come home"} (dw1-e). The motivation is not the data itself, but the state of the object, giving habits a visible change in the home.

\subsubsection{Personal Expectation in Data Physicalizations Design}
\textbf{The need for a customizable incentive structure.} As \textit{"somebody will prefer a [...] bitter coffee"} (dw4-e), the reinforcement itself would need to be adjustable to individual taste. dw11-ne made this a condition of use, finding the coffee machine interesting \textit{"but [...] would require a way to personalize it more"} to get the best behavior change.
 
\textbf{Need for customization in design.} Every group raised a need for customization, but at different levels. For example, the lamp and the drink container were designed with a customizable appearance, and the coffee machine had interchangeable beans to suit taste. W1-ne considered customization in the pillow as they \textit{"thought about basing the design around what the user wanted"} (dw3-ne), but did not pursue it. 

\subsection{Challenges in Designing a Data Physicalization for Everyone}
\subsubsection{Weighing Design Choices against Real Usage} 
\textbf{Ambiguity in data interpretation.} Participants identified ambiguities in each other's designs during the Q\&A. dw1-e asked the pillow group \textit{"if [the black bar] takes all the space, you will not be able to have any idea on your bedtime, right?"}, to which dw3-ne replied that \textit{"it is pretty hard to give a good sense of scale on this type of data"} and proposed connecting the object to a phone application for exact numbers. Similarly, dw14-ne noted that the coffee machine \textit{"did not give me any foundation of whether you slept too short or too long."}
 
\textbf{Thinking about feasibility and comfort.} The lamp group told the LLM that \textit{"in practice, it is physically impossible to expand the cylinder radius the way it is shown,"} while the pillow group grounded their design in \textit{"flexible liquid ink screens"} (dw3-ne), but anticipated that it would be \textit{"not a very comfortable pillow for sure."}

\subsubsection{Practical Implications of Data Physicalizations}
\textbf{Practical data physicalization integrates into an everyday activity.} Participants valued designs that do not require a deliberate act of checking. dw11-ne valued the coffee machine as it takes away decisions in the morning, as \textit{"instead of me having to think about like, ah, should I make a normal coffee or make espresso or strong or mild, the machine does it for me."}
 
\textbf{Space constraints and placement in home.} Placement in the house was a recurring point, with dw11-ne noting that a physicalization should \textit{"not take up space on the table/shelf"} and W1-e wanting a \textit{"small lamp that fits everywhere (table, bedside table, ...)"}. The drink container is also designed to be placed anywhere.

\subsubsection{Designers' Blind Spots}
\textbf{A good idea does not equal stickiness.} W2-ne asked in their notes \textit{"will it bore you and [...] just ignore it at one point?"} dw15-ne stated that even if they liked the concept, they \textit{"will ignore [the data physicalization] for sure"} if they did not see relevance in what was being tracked, highlighting questions about the longevity of the positive effect of physicalizations.
 
\textbf{Design is shaped by personal experience.} Asked if the lamp would already change during the night, dw1-e recognized that their own habits had shaped the group's design, as they are \textit{"not the kind of person that wake up during the night, I did not think about that."} 

\subsection{Expressive and Extensive Design Vocabulary}
\subsubsection{Data Physicalization as a Multisensory Experience}
\textbf{Change in the object's appearance as an indicator of sleep performance.} Three out of four encodings were based on the visual channel, across light, color, and shape change. The lamp encoded the variables through light and color, as did the pillow, which encoded them through the size and position of the black bar. The drink container shows sleep latency based on its colored part.
 
\textbf{Taste as an experiential encoding of sleep performance.} The coffee machine encoded latency in the mix of the drink, giving an encoding based on experience rather than appearance.

\subsubsection{Contrasting Design Languages for Data Physicalizations}
\textbf{Designed as an art object.} Only W1-e treated the physicalization primarily as an aesthetic object, with the lamp's form and lighting carrying the data rather than serving any other function, resembling an art piece.
 
\textbf{Designed to fit a utilitarian concept.} The remaining groups did not want an object that exists only to display data. dw6-e stated that they \textit{"don't want extra objects that serve one purpose only."} Early design ideas attached the data to something already present in the home, like clocks, lights, speakers, a coffee machine, or a smart mirror connected to a toothbrush.

\subsection{Sentiment Towards Data Physicalization} 
During the debrief, participants reflected on whether they would use a data physicalization themselves. Their answers differed between the two experience groups, both in their agreement and in the conditions under which they would use one. Participants without prior wearable experience were consistently conditional about the idea of data physicalizations. dw11-ne would use the bottle idea \textit{"if it would work automatically"} but found it \textit{"difficult to imagine."} dw3-ne would use the pillow idea for its novelty, but objected to wearables in general, \textit{"as I think it does more harm than good by causing stress over numbers."} dw2-ne was not opposed to using a data physicalization, but directed their preference towards the data displayed, stating \textit{"Well, I would not [be] against using them. [...] I think it would be more interesting to be other data."}

Participants with prior knowledge of wearables were more readily affirmative, framing the usefulness of physicalizations against their current and previous use of their devices. dw10-e would use one, as it is \textit{"bit more useful than just data on my phone [...] I can see it when I return to room."} dw1-e was also positive, referring to the change in looks of a data physicalization over time being motivating. dw6-e connected it directly to their use case, explaining why they stopped using the smartwatch during the night and what would need to change:

\begin{quote}
    dw6-e: \textit{"I actually used to try to sleep with my Garmin watch and then I stopped with it [...] I got more stressed about it than it was actually useful. But if I could combine it with something I do every day, you know, really like, maybe coffee, it would be happy, it would be nice to have that."}
\end{quote}

\begin{table}[htb!]
  \caption{Post-survey Likert responses by prior wearable experience.}
  \label{tab:post-survey}
  \centering
  \small\setlength{\tabcolsep}{4pt}
  \begin{tabular}{@{}lcccccccc@{}}
    \toprule
    & \multicolumn{2}{c}{Experienced} & \multicolumn{2}{c}{Non-exp.} & \multicolumn{4}{c}{Mann--Whitney $U$ test}\\
    \cmidrule(lr){2-3}\cmidrule(lr){4-5}\cmidrule(lr){6-9}
    Item & \textit{Mdn} & \textit{M} & \textit{Mdn} & \textit{M} & $p$ & $q$\,(BH) & $r$ & CLES\\
    \midrule
    Effective for health-tracking      & 3 & 3.4 & 2 & 2.2 & .010 & .064 & .65 & .87\\
    Effective for behavior change      & 4 & 3.6 & 4 & 3.3 & .556 & .556 & .15 & .59\\
    Would use the data physicalization & 5 & 4.3 & 3 & 3.1 & .038 & .064 & .52 & .81\\
    Attractiveness                     & 4 & 4.3 & 3 & 3.1 & .045 & .064 & .50 & .79\\
    Interested in designing own        & 4 & 3.9 & 4 & 3.6 & .465 & .543 & .18 & .61\\
    Interested in buying professional  & 4 & 4.1 & 3 & 3.1 & .046 & .064 & .50 & .79\\
    Would improve wearables            & 5 & 4.6 & 4 & 3.8 & .043 & .064 & .50 & .78\\
    \bottomrule
  \end{tabular}
\end{table}

Across the seven five-point Likert scale post-survey questions, experienced participants rated data physicalizations more favorably than non-experienced participants on all seven items (Table~\ref{tab:post-survey}). Given group sizes of seven and nine, we report these differences descriptively. For transparency, we ran two-tailed Mann-Whitney U tests~\cite{mann_test_1947,nachar_mann-whitney_2008} and applied the Benjamini-Hochberg correction~\cite{benjamini_controlling_1995} to account for false discovery rate; five items were significant with $p < .05$ uncorrected, but no item met $q < .05$. At this sample size, the correction leaves little power to separate individual items. Therefore, we read the post-survey responses not as question-level confirmation but as a convergent pattern alongside our qualitative findings that experienced participants more often articulate a need to supplement screen-based feedback. The two groups differed the least on the interest in designing one's own and on whether such a physicalization would promote behavior change, which were both positive.

\section{Discussion}
Our literature review shows that data physicalizations for wearable health data are rare within the literature it covers, and none are commercially available. The gap between data physicalizations and wearable health-tracking data is notable, as the domain seems to be where the concept can be beneficial and augment the use of wearables. However, this scarcity in the literature raises the question why this is the case. In our workshops, we explored how data physicalizations resonate with different types of prospective users and sought to understand whether the bottleneck in development stems from the use case for potential adopters.

We answer our two research questions from the qualitative findings, with the post-survey responses as a convergent signal:
\begin{enumerate}
    \item[\textbf{RQ1:}] Participants considered data physicalizations a potential supplement to screens. Participants showed general interest in designing and personalizing an object and believed that data physicalizations could help with encouraging behavioral changes.
    \item[\textbf{RQ2:}] Previous experience with health-tracking wearables shapes the terms on which the concept of wearable data and data physicalizations resonates with an individual. Both groups received the concept positively and raised similar practical conditions, but differed in how much need they saw.
\end{enumerate}

\subsection{Design Implications}
Participants' designs show what data physicalizations need to offer to serve as a supplement to screens (RQ1).

\textbf{Personalization is a requirement.} Every group raised customization as an important requirement. The lamp and drink container had adjustable colors, and the coffee machine's bean type can be changed. In addition, it was mentioned throughout discussions and the participants' notes. During the discussion, the lamp group hit a designer's blind spot, where they had not considered a design choice from the view of potential other users, as they themselves had not experienced it. A rhythm that fits one user might not fit another one. If data physicalizations are to reduce the barrier for reflection, they need to be able to integrate into a user's daily routine and be adapted to the individual. This extends calls for customizable wearables~\cite{jarusriboonchai_customisable_2019} from the device to the representation of its data.

\textbf{Make the reinforcement configurable.} Groups designed their physicalizations to respond differently to good and bad sleep, but did not agree on what was an appropriate response. One participant objected to the coffee machine's incentive structure, wanting to configure the beans so as not to be punished for poor sleep. Whether a design motivates or discourages behavior change depends on the person, rather than the design, so the reinforcement itself needs to be adjustable. This goes beyond prior work on gamification, which shows that negative feedback, such as losing a contest or a low leaderboard position, can have adverse effects~\cite{leclerq2018gamification,schloemmel2021gamification}. Our participants did not only want to avoid negative feedback, but to decide for themselves how the object responds.

\textbf{Give the object a reason to be in the home.} Groups did not want a new object that exists solely to display data. They wanted a justification for the space it takes. We observed two approaches. Most groups designed a physicalization for utility, giving the object a secondary use like the bottle or the coffee machine. One group took the opposite approach, making something worth having for its appearance alone. Utility and beauty are two different answers to the same question of why a user would want an additional object in their home. This mirrors prior physicalizations that embed data into everyday artifacts in the home~\cite{houben_physikit_2016,ju_bookly_2019,lee_dayclo_2020}.

\textbf{Design for sustained use.} Participants repeatedly raised the risk of losing interest. One group mentioned in their own notes whether the user would eventually get bored of the design and a participant who liked the concept was not sure if it would stick. These points highlight a gap in current research, where deployments average 24.35 days. This short period is not enough to surface usage patterns after the honeymoon phase.

\textbf{Users' viewpoints conflict between what they want in health-tracking wearables and what physicalizations they design.} Asked to define a wearable, they reached for words like unobtrusive and discreet, yet the physicalizations they designed are the opposite: intrusive and at times punishing. That intrusiveness is an interesting side effect, as it makes the physicalization hard to overlook and possibly lowers the barrier for reflection, but also runs against what participants said they valued in a tracking device. This might be how an experienced wearable user can get back to reflecting their data after abandoning their wearable. This imposes a possible constraint on personalized designs. 

\textbf{Data physicalization could ease the tension between users' expectations of wearables.} Participants named unmeasurable qualities as the most important for good sleep, while wearables can only supply objective measurement which they did value. A physicalization placed in the bedroom could ease this tension. The physicalization could act on subjective values to make the environment more comfortable (e.g., dimming light, adjusting sound, or changing humidity) while also displaying the measurements from the health-tracking wearable.

Taken together, several of these implications echo established principles for personal informatics and data physicalization, such as personalization and integration into everyday life~\cite{jarusriboonchai_customisable_2019,sauve_physecology_2022}. Our workshops add three aspects that go beyond these principles. Participants wanted to configure how the object responds to their data, the object needs a reason to be in the home beyond displaying data, and the intrusive designs participants created conflict with the unobtrusiveness they expect from a wearable.

\subsection{Resonance}
The difference between the experience groups lies less in whether participants were open to data physicalizations than in why (RQ2). Participants who have prior experience with health-tracking wearables expressed their interest in data physicalizations more directly, anchoring it to concrete failures of their own screen-based devices; they also raised conditions, such as fitting the object into their daily routines (e.g., dw6-e). Participants in these groups stated outright that they wanted to use data physicalizations as a supplement to screens. The post-survey responses point in the same direction. Participants with no experience were not against using them, but saw less of a need for the combination of wearables and data physicalizations. Both groups raised similar practical concerns, such as feasibility, comfort, and placement in the home.

This divide matters because participants who already have experience with the current screen-based feedback systems found screen-based applications insufficient, even to the point of stopping tracking certain attributes. This is in line with prior work on why people abandon personal tracking devices~\cite{lazar2015abandonment,clawson2015abandonment,attig2020abandonment}, and suggests that data physicalizations could reach users who have already disengaged from screen-based feedback. Having used wearables, they know the current presentation does not help improve their habits, which informs their willingness to try data physicalizations. The lower interest of the non-experienced group, by contrast, likely reflects that they have not yet run into those failures rather than a rejection of the concept.

\subsection{Route Forward}
The scarcity of data physicalizations in the wearable health-tracking space does not appear to stem from a lack of interest among the potential users in our workshops. To push data physicalization forward in the wearable health-tracking space, a consumer grade product might not be the answer. Instead, a possible solution could be to form a maker space where participants build their own data physicalizations, choosing which signals they want and what form appeals to them. It would allow interested users to build and personalize their own data physicalizations with the support of designers, opening the concept to more people. Creating and building a customized physicalization can strengthen the connection to the object~\cite{orth2018meaningful}, potentially motivating better reflection on the data. Workshop formats and toolkits already lower the barrier to constructing physicalizations for non-experts~\cite{huron_lets_2017,bakhtiari_clayphys_2026}, and constructing a personal physicalization can support self-reflection~\cite{thudt_2018_self-reflection}. A maker space could build on these approaches for wearable health data.

Our workshops suggest that LLMs could help people articulate and visualize physicalization concepts, although the study was not designed to evaluate this. Facilitators helped with phrasing the prompts and four participants reported formal design training, which may have influenced how the groups used the LLM. All groups designed their own physicalization concept in Phase 3 without LLM access. In Phase 4 they used it as a tool to better articulate and solidify their ideas to create visualizations. W1-e and W2-ne used their original sketches as input and iterated the idea with the LLM. W1-ne started with a more general description of the task but ended up steering the LLM back to their initial sketch idea. W2-e used a detailed textual description to start with and chose its final concept after visualizing all four ideas. We observed that groups refined their designs and rejected the outputs of the LLM, using it as a tool to assist them in finalizing their ideas from the design phase.

\section{Limitations and Future Work}
A limitation of this study is the demographics of our participants. Most of the participants were students, male, technologically proficient, and young adults. The absence of viewpoints from a more diverse participant pool could limit generalizability. Participants were recruited via convenience sampling, meaning that they were likely interested in the concept of physiological sensing data. Because participants were self-selected for a study on physiological sensing, experienced participants may be those already predisposed to seek alternatives to screens. We therefore read the experience effect as consistent with, but not isolated from, interest-based self-selection. However, there was a diversity in experience with wearable health-tracking devices and most of the participants were not familiar with data physicalizations. In the post-survey, participants rated their own group's design for three items, so differences between the experience groups may partly reflect differences between the designs. Design workshops themselves put limitations on what participants can create due to the structure and time limitations for different stages. Our workshops establish openness to the concept and the conditions that participants attach to it. They do not establish adoption or sustained use, which would require deploying working artifacts. Nevertheless, the workshops indicate that participants considered data physicalization a potential supplement to screen-based data presentations.

Future work should focus on iterative design experiments in which participants can experience the fabrication of their objects for use and long-term testing. Having participants design for aspects other than sleep, such as activity or habit tracking, or for more complex physiological data and subjective states such as stress, could uncover more unarticulated needs and show how far our findings generalize beyond sleep. As a next step, we plan to set up a maker space where people can create their own data physicalizations, bringing designers and engineers together. In this way, the concept of data physicalizations in the wearable health-tracking space can be pushed forward. In addition, it is also vital to expand the demographic representation for the broader development and understanding of data physicalization. 

\section{Conclusion}
Wearable health-tracking devices produce more physiological data than ever, but data representations still lag behind user needs. Wearers are limited by the options that a manufacturer gives them, which is often ineffective in causing behavior change and leads to abandonment of the devices. Data physicalizations offer a promising addition to current data delivery methods, yet our literature review found few that draw on data from health-tracking wearables and none that are commercially available. To understand whether this lack of development is reflected by a lack of user interest, we held two workshops in which the groups were split by prior experience with wearables to explore for whom the concept is appropriate. The reception was positive among participants with wearable experience and more mixed among those without it. Experienced participants anchored their interest in concrete failures of their own screen-based devices, while both groups raised similar practical conditions. Across both groups, customization emerged as a requirement. We therefore argue that data physicalizations might be difficult to push forward as a consumer product, and instead see an opportunity in forming a maker space where interested users can build and design their own data physicalizations with the support of professional designers. Within such a maker space, LLMs could further help users visualize their own data physicalization concepts, which future work should examine. Together, these could help push data physicalizations further into the wearable health space and finally give users additional viable options to present their personal health-tracking data.

\section*{Acknowledgements}

This work was supported by a grant from the Tateisi Science \& Technology Foundation (S) and by JST BOOST, Grant Number JPMJBS2401.

\bibliographystyle{plainnat}
\bibliography{references}

\clearpage
\begin{appendices}

\section{Search Query for Scopus}
\label{app:scopus-query}
The complete query for the Scopus search. We searched for data physicalization and physical visualization in British and American English writing between the years 2015 and 2026 in the English language.

\begin{verbatim}
TITLE-ABS-KEY ( "Data Physicalization" OR "Data Physicalisation"
  OR "Physical Visualization" OR "Physical Visualisation" )
AND PUBYEAR > 2014 AND PUBYEAR < 2027
AND ( LIMIT-TO ( LANGUAGE , "English" ) )
\end{verbatim}

\section{PRISMA Flow-Chart}
\label{app:prisma-flow}
\begin{figure}[htb!]
  \centering
  \includegraphics[width=.9\textwidth]{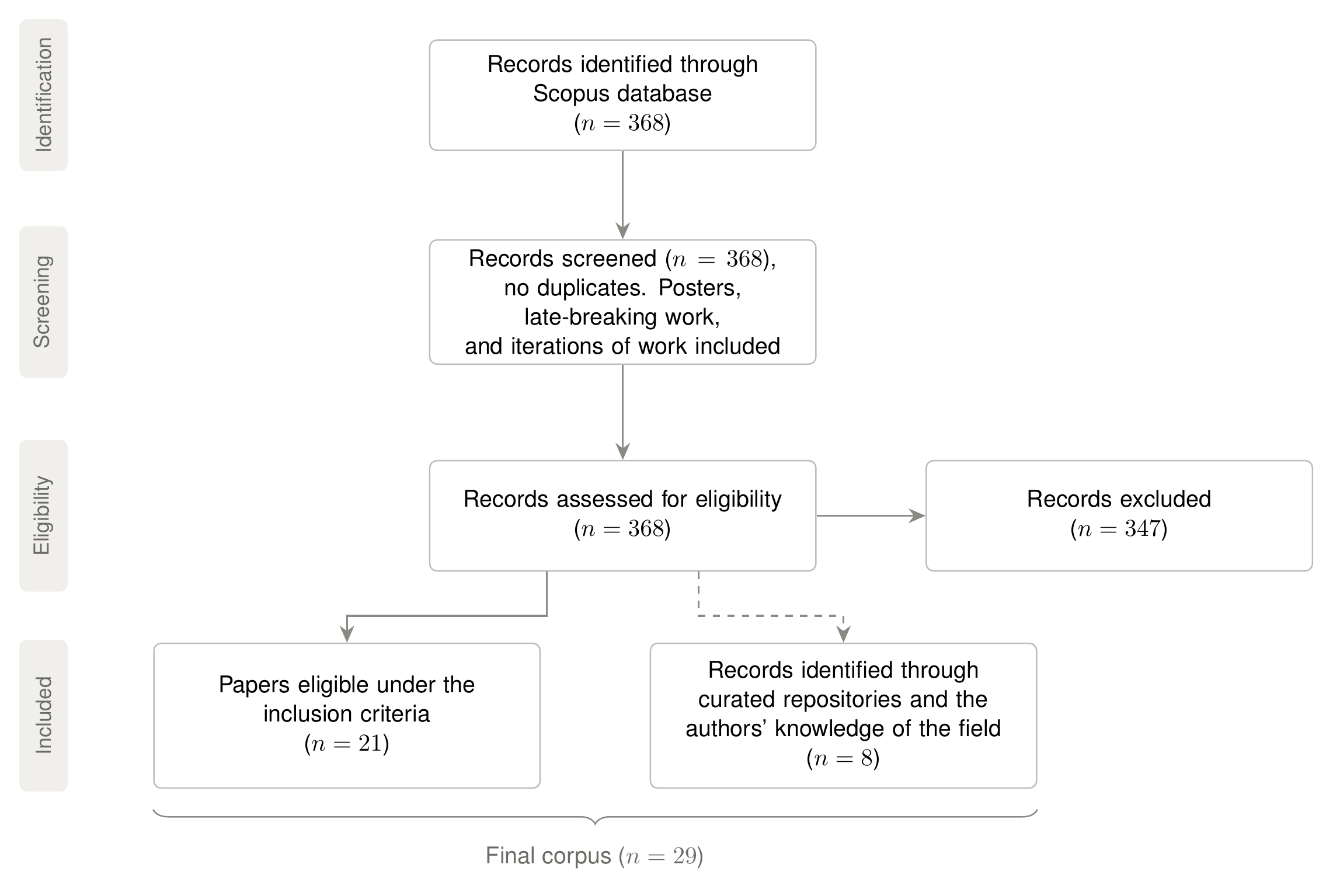}
  \caption{Selection process for the review corpus, following PRISMA-ScR.}
  \label{fig:prisma}
\end{figure}

\section{Workshop Materials}
\label{app:workshop-materials}
The questions and task descriptions as presented to participants on the workshop slides.

\subsection{Phase 1 - Individual Brainstorming}
Participants were asked to write down the first thing that came to mind without changing it. Each metaphorical question was preceded by the instruction to close their eyes and take a deep breath.

\textbf{Metaphorical questions.}
\begin{enumerate}
  \item Think of a good night's sleep. Now imagine that feeling as a color. What is the strongest color you see?
  \item Think about a bad night's sleep. Now imagine that bad night's sleep as an animal. What animal do you see?
  \item Think about your bedtime. Now imagine your bedtime as sound. What sound do you hear?
\end{enumerate}

\textbf{Reflective questions.}
\begin{enumerate}
  \item What do you think is the most important thing for having a good night of sleep?
  \item Your friend (they have no medical condition) has problems falling asleep. What would be one piece of advice you would tell them?
\end{enumerate}

\subsection{Phase 2 - Introduction}
Each question was answered in the notebook before the corresponding material was presented.
\begin{enumerate}
  \item What do you think a ``wearable'' is? What forms do you think they take?
  \item What features do you think wearables track? What do you think would be/is the most important feature for you?
  \item When it comes to sleep, what would you want a wearable to track? And why does that matter to you? (List up to three features.)
  \item Before we define it: What do you think a data object does?
\end{enumerate}

\subsection{Phase 3 - Group Design Task}
\begin{quote}
Imagine you are working for a non-profit tech organization, and they have asked your team to create a prototype of a dynamic data object that shows the following sleep features: Bedtime (the moment you get into bed to sleep) and Sleep Latency (how long it takes you to fall asleep once you're in bed). The data object should be appropriate to be placed in a person's living room and/or bedroom and change with the data it receives. You don't need to worry about how the data is collected.
\end{quote}

\section{Large Language Model Prompts}
\label{app:llm-prompts}
\subsection{Workshop 1}
\subsubsection{Experienced Group}

\begin{enumerate}
  \item I want you to design a data object that dynamically represents Bed Time (the time you went to bed) and Sleep Latency. Use the pictures as reference. We have Upper POV and Side POV, can you create an 3D representation? It is a lamp that is cylindrical, the thickness represents the bedtime. The height of the light (in blue) represents the sleep latency. (Fig.~\ref{fig:w1e-design} (left) was attached.)
  \item Can you first create a 2D representation of our uploaded sketches. There are also annotations on the paper.
  \item You have the 3D object. However, in practice it is physically impossible to expand the cylinder radius the way it is shown. Can you think of a way to make this possible?
  \item The posts should be fixed on the side, and the middle post contains flexible glass like paper that rolls or unrolls based on your bedtime. The top of the lamp shows you your bed time based on a 24 section circle that light based on when you went to bed. The paper changes color based on your sleep latency by LED lights (flexible glass conducting the light).
  \item They are two external bars that contain the light sources. The lights can be turned on individually along the height. So how far the light grows represents the time latency (left bar is hours, right one is minutes). These mechanisms then need 2 flexible glasses (one by external bar) to work perfectly. The bedtime is shown thanks to a cap on the upper side that has 24 concentric circles representing the 24 hours.
\end{enumerate}

\subsubsection{Non-Experienced Group}
\begin{enumerate}
  \item We want to design a physical object that shows/represents nightly bed time and sleep latency. It should not be a screen like a phone or laptop. It should be usable in the bedroom or living room.
\end{enumerate}

\textbf{Model-initiated preference elicitation.} Following the prompt, Claude Sonnet presented three multiple-choice questions. The group's selections are given below.

\begin{quote}
\begin{description}
  \item[Q:] How would sleep latency (time to fall asleep) get captured each night?
  \item[A:] Automatic, from phone/wearable data
  \item[Q:] Should the object show just tonight, or a pattern over time?
  \item[A:] Just tonight (resets daily)
  \item[Q:] What kind of mechanism appeals to you most?
  \item[A:] Light-based (glow, dim, color)
\end{description}
\end{quote}

\begin{enumerate}
\setcounter{enumi}{1}
  \item represent it in black and white, no numbers, on a pillow.
  \item We meant, in a physical pillow (shape) without colorful, just white and black, and need to understand the most two important factors: bedtime and sleep latency easily 
  \item Please create a more realistic image of a pillow with the circles replaced by a vertical stripe with varying width (depending on the latency). Placement should be left to right based bedtime.
\end{enumerate}

\subsection{Workshop 2}
\subsubsection{Experienced Group}
\begin{enumerate}
  \item Create a visualization of stickers that shows probabilistic distribution of bedtime and sleep latency, which is calculated from data all over the world. When the user wakes up, the user sees the bedtime and latency as a timeline, with an arrow. This allows the user to see disparity from average.  
  \item Combine the charts into one graph, showing both bedtime and latency. There are icons showing the user's bedtime and latency. Icons can be positive or negative based on timing.
  \item Next, please give a visualization of a 3D printed houseplant with three stages (dead, alive, and blooming). On the pot, there should be an e-ink display that shows the bedtime and latency. The houseplant's status depends on both the bedtime and latency (better = blooming). Please show the 3 stages.
  \item Next, please show a visualization of a coffee machine that prepares a morning drink depending on your bedtime and latency. If your latency is appropriate, the ratio will be a perfect 1-1 latte. If latency is not optimal, the quality of espresso will increase (in either direction). Meaning bad latency equals stronger lattes.
  \item Next, create a visualization of a sleep clock, that takes your bedtime and latency. based on the user's personal preferences, the clock plays a wakeup alarm that matches how well the user slept (latency and bedtime). Good sleep results in ocean/sea sounds. Bad = thunder. The clock should show an image that matches the sound.
\end{enumerate}

\subsubsection{Non-Experienced Group}
\begin{enumerate}
  \item Context: You are tasked with designing a data object. It should encode the bed time (time you went to bed) and sleep latency (the time you take to fall asleep). The picture shows our prototype idea. We want to create a 2D sketch of our idea.

  Our idea: It is a box that prints the container and fills it up with liquid. The liquid is personalized based on the user. The amount of liquid or liquid color decodes the sleep latency and the bed time is printed on the container. There are two markings on the container. When the liquid is in between the two markings your sleep latency is good.

  Your task: Plan how to design it and then apply the plan and design a 2D sketch.

  Warnings: Only worry about the design (not about feasibility). Ask me any questions on how to design and what is missing.
\end{enumerate}

\textbf{Model-initiated clarification.} In response to the explicit instruction to ask questions, Claude Opus posed three follow-ups. The group's answers are given below.

\begin{quote}
\begin{description}
  \item[Q:] Should MORE liquid mean a LONGER sleep latency (took longer to fall asleep), or a SHORTER one?
  \item[A:] The liquid should be the same amount every time, but the amount of colored liquid represents the sleep latency. The more colored liquid you have the higher the sleep latency is.
  \item[Q:] What should the liquid color represent?
  \item[A:] Something else entirely (e.g. drink/personalization type)
  \item[Q:] Should the two threshold marks be the same for everyone, or personalized per user?
  \item[A:] Personalized to the user's own history
\end{description}
\end{quote}

\begin{enumerate}
\setcounter{enumi}{1}
  \item The marking of the sleep latency range (minimum line and maximum line) needs to be clearly marked on the bottle for easy interpretation.

\end{enumerate}

\newpage
\section{Codebook}
\label{app:codebook}
\begin{table}[h!]
\centering
\caption{Codebook of the thematic analysis, showing themes, sub-themes, and codes.}
\label{tab:codebook}
\begin{tabular}{p{0.22\textwidth}p{0.26\textwidth}p{0.42\textwidth}}
\toprule
\textbf{Theme} & \textbf{Sub-theme} & \textbf{Codes} \\
\midrule
\textbf{Tension Between Individual Preference and the Output of Health-Tracking Devices}
& Unmeasurable Experience Most Important for Good Sleep
& Subjective and psychological factors matter most for good sleep \\
\cmidrule(l){2-3}
& Physiological Measurements Tracking Wants and Needs
& Tracking sleep and activity \\
\cmidrule(l){2-3}
& Personal Expectations of Design in Wearables
& Wish for customization of data presentation and processing \newline
  Wearable as a passive, unobtrusive everyday object \\
\midrule
\textbf{Desirable Modes of Interaction}
& Data Easily Interpretable but Visually Abstract
& Data needs to be legible at a glance \newline
  Data should not be directly visually represented, but experienced \\
\cmidrule(l){2-3}
& Data Physicalization as a Tool to Improve and Motivate Change
& Data physicalization confronts users with their sleep quality \newline
  Tension between positive and negative reinforcement \newline
  Data physicalization as a behavior change tool \\
\cmidrule(l){2-3}
& Personal Expectation in Data Physicalizations Design
& The need for a customizable incentive structure \newline
  Need for customization in design \\
\midrule
\textbf{Challenges in Designing a Data Physicalization for Everyone}
& Weighing Design Choices against Real Usage
& Ambiguity in data interpretation \newline
  Thinking about feasibility and comfort \\
\cmidrule(l){2-3}
& Practical Implications of Data Physicalizations
& Practical data physicalization integrates into an everyday activity \newline
  Space constraints and placement in home \\
\cmidrule(l){2-3}
& Designers' Blind Spots
& A good idea does not equal stickiness \newline
  Design is shaped by personal experience \\
\midrule
\textbf{Expressive and Extensive Design Vocabulary}
& Data Physicalization as a Multisensory Experience
& Change in the object's appearance as an indicator of sleep performance \newline
  Taste as an experiential encoding of sleep performance \\
\cmidrule(l){2-3}
& Contrasting Design Languages for Data Physicalizations
& Designed as an art object \newline
  Designed to fit a utilitarian concept \\
\bottomrule
\end{tabular}
\end{table}

\end{appendices}

\end{document}